\ifx\XeTeXversion\undefined\ifdefined\pdfoutput\pdfoutput=1\fi\fi
\documentclass[10pt,letterpaper]{article}

\usepackage[margin=0.85in]{geometry}
\usepackage[numbers,sort&compress]{natbib}
\usepackage{amsmath}
\usepackage{iftex}
\ifPDFTeX
  \usepackage[T1]{fontenc}
  \usepackage{newtxtext}
  \usepackage{newtxmath}
  \usepackage[scaled=0.85]{inconsolata}
\else
  \usepackage{newtxtext}
  \usepackage{newtxmath}
\fi
\usepackage{bm}
\usepackage{microtype}
\usepackage{graphicx}
\usepackage{xcolor}
\usepackage{enumitem}
\usepackage{booktabs,tabularx,multirow,array,makecell,caption}
\usepackage{subcaption}
\usepackage{flafter}
\usepackage{placeins}
\usepackage{hyperref}
\makeatletter
\renewcommand\section{\@startsection{section}{1}{\z@}{-1.8ex \@plus -0.5ex \@minus -0.2ex}{0.9ex \@plus 0.2ex}{\normalfont\large\bfseries}}
\renewcommand\subsection{\@startsection{subsection}{2}{\z@}{-1.4ex \@plus -0.4ex \@minus -0.2ex}{0.6ex \@plus 0.15ex}{\normalfont\normalsize\bfseries}}
\renewcommand\paragraph{\@startsection{paragraph}{4}{\z@}{1.0ex \@plus 0.3ex \@minus 0.15ex}{-0.8em}{\normalfont\normalsize\bfseries}}
\makeatother

\definecolor{accent}{HTML}{9C3822}
\hypersetup{colorlinks=true, linkcolor=accent, citecolor=accent, urlcolor=accent}

\title{\textbf{Fast Tokens, Slow Agents: Diagnosing and Eliminating Harness Bottlenecks in Visual-Feedback Coding Agents}}

\author{
  \small Xiyang Chen (Az), Enmao Lv, Wei Wei, Pengbin Lv, Chenglong Pan, Jingxuan Peng,\\[-1pt]
  \small Shuaishuai Han, Guangya Jiang, Shaojun Luo, Xin Tang, Guangyue Chen, Yinzhen He,\\[-1pt]
  \small Zheng Zhang, Jintao Han, Wenjie Liu, Xiaojing Shao, Zhaoqiao Zhan, Yao Deng\\[3pt]
  \normalsize Baidu Inc.
}
\date{December 2026}

\begin{document}
\maketitle

\begin{abstract}
Serving a frontier model at 1,100--1,700~tok/s streaming decode (2.2k--3.2k~tok/s on plain text) led us to expect one-minute Web3D delivery.
Instead, diorama tasks routinely took 15--50~minutes.
Through 21 longitudinal sessions, a 9-run speed-tier matrix (9/9~PASS across 50, 250, and native tiers; temperature $\tau{=}1.0$), white-box SGLang forensics, and silicon A/B validation under unified accounting, we establish four findings.
First, decode speed and harness design undergo a sharp phase transition: a warm stateful harness scales 14.70$\times$ from 50 to 1,566~tok/s, while bare decode share collapses 77.7\% $\to$ 13.2\% (anchored at the post-patch native bare run).
This widens the bare-vs.-warm gap from 1.09$\times$ to 2.41$\times$ (4.06$\times$ vs.\ controlled Legacy-Skill).
Second, legacy heavy skills trail bare runs by 1.29$\times$--2.5$\times$, while soft prose rules suffer cross-scene drift on an unseen tram task and verbatim \emph{Prompt Lawyering}.
Bundling physical HTTP~403 gating with budget-free smoke failures eliminates bypasses (45 $\to$ 0) for a 1.82$\times$ identical-prompt speedup.
Third, inline screenshots cause a 10.6$\times$ proxy time-to-first-token (TTFT) surge via prefix-salt invalidation, serial CPU preprocessing, and 100~MiB vision-language model (VLM) cache thrashing, while exclusive batch-size-1 ($\mathrm{BS}{=}1$) decode incurs zero image penalty.
Fourth, a lossless two-stage serving fix restores 99.66\% RadixCache hits and cuts TTFT (unconfounded 2.94$\times$/call; 4.66$\times$ raw cumulative), leaving cold local tools at 75.3\%--77.2\% of residual wall time ($\sim$55\% under hardware-GPU browsers).
Across 34/34 offline WebGL deliveries, fast visual-feedback agents require co-designing lossless multimodal serving with warm, hard-locked harnesses.
\end{abstract}

\section{Introduction}
\label{sec:intro}

Deploying DeepSeek-V4.1-Flash~\citep{deepseekv41flash2026} on an 8-GPU tensor-parallel (TP8+EP1) native SGLang~\citep{zheng2024sglang} node at 1,100--1,700~tok/s proxy-weighted streaming decode led us to expect one-minute Web3D diorama delivery.
Instead, building an interactive rainy-night Japanese convenience store (\emph{konbini}) in Three.js routinely consumed 15 to 50~minutes of active wall time.

Two scope points ground this paradox.
First, on the same 8-GPU node, short plain-text decode reaches 2.2k--3.2k~tok/s and 128--256K code buckets sustain 1,875--2,488~tok/s (\S\ref{sec:rq3}); our 1,100--1,700~tok/s headline specifically denotes proxy-weighted streaming decode $v_{\text{dec}}$ (Eq.~\eqref{eq:rates}) in long-horizon multimodal sessions ($\sim$62\% reasoning characters, 128K--500K contexts, short multi-turn bursts).
Second, the 15--50~minute wall reflects a real community pain point: an ecological audit of 20 publicly archived deliveries on the same diorama archetype across 7 model families and 13 authors~\citep{promptwarehouse175,ecologicalsnapshot2026} yields a 31.97~min median, with 85.0\% taking $\ge$15~min (\S\ref{sec:discussion}, Appendix~\ref{app:ecological}).
Most community runs execute at 30--150~tok/s API tiers where decode dominates; our controlled study isolates why multi-tens-of-minutes walls persist past 1,500~tok/s (quarantining crowdsourced reports strictly as external grounding, never as baselines or speedup denominators).

\begin{figure}[t]
  \centering
  \includegraphics[width=0.92\textwidth]{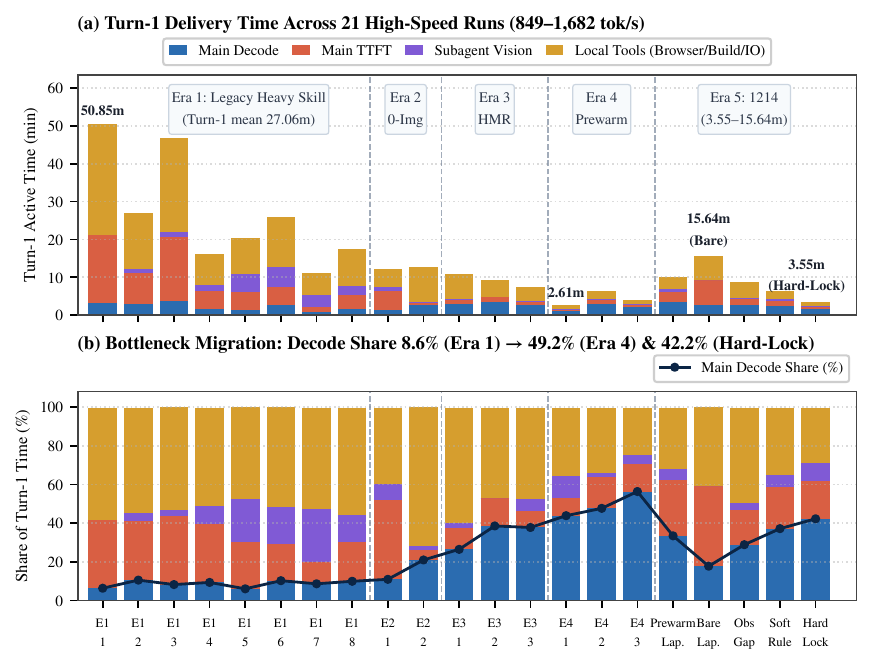}
  \caption{Turn-1 bottleneck migration across 21 longitudinal high-speed Web3D sessions (semantic labels map 1:1 to Table~\ref{tab:run_map}). (a)~Eliminating multimodal TTFT cliffs and cold builds shrinks active wall time by an order of magnitude from legacy skills to prewarmed HMR and Hard-Lock. (b)~Main decode share rebounds from under a tenth in Era~1 to nearly half once non-decode walls vanish.}
  \label{fig:migration}
\end{figure}

Interactive Web3D diorama engineering---delivering offline Three.js HTML with lighting, custom shaders, animated weather/water, and orbit controls---tightly couples multi-module synthesis, browser execution, and iterative multimodal visual verification.
Whereas prior agent and 3D benchmarks evaluate repository repair, web navigation, or one-shot synthesis at conventional speeds~\citep{jimenez2024swebench,sweagent2024,zhou2024webarena,xie2024osworld,worldbench2026,worldcoder2026,skillsbench2026,agentsmd2026}, we trace full-stack bottleneck migration across a 30$\times$ decode speedup (Figure~\ref{fig:migration}) via four research questions:
\textbf{RQ1 (\S\ref{sec:rq1}):} How do bottlenecks shift across 50, 250, and $>$1,500~tok/s under bare, legacy-skill, and warm harnesses?
\textbf{RQ2 (\S\ref{sec:rq2}):} Why do legacy heavy skills trail bare runs, and why do soft prose rules fail strong reasoning policies?
\textbf{RQ3 (\S\ref{sec:rq3}):} Why do inline screenshots trigger an order-of-magnitude time-to-first-token (TTFT) surge and apparent decode slowdown?
\textbf{RQ4 (\S\ref{sec:rq4}):} How much latency does a lossless serving fix reclaim on silicon, and what dominates once server cliffs vanish?

We make four contributions.
(1)~Unified main-track Turn-1 accounting (\S\ref{sec:methodology}) strips debrief inflation, prevents concurrent subagents from deflating local tool shares, and refutes the illusion that model snapshot 1214 is inherently much faster than bare 1017.
(2)~Amdahl analysis and a 9-run controlled matrix (9/9~PASS, $\tau{=}1.0$) prove a sharp phase transition near 250~tok/s, yielding 14.70$\times$ warm scaling while widening the bare-vs.-warm gap from 1.09$\times$ to 2.41$\times$ on the post-patch native bare anchor (4.06$\times$ vs.\ controlled Legacy-Skill).
(3)~We diagnose cross-scene drift on an unseen tram scene and verbatim \emph{Prompt Lawyering} on the convenience store, resolving bypasses (45 $\to$ 0) on identical prompts via a bundled intervention (HTTP~403 gating + free smoke-fail budget) for a 1.82$\times$ speedup.
(4)~White-box SGLang forensics isolate three coupled TTFT causes and zero batch-size-1 ($\mathrm{BS}{=}1$) image decode penalty; a lossless two-stage silicon fix then restores 99.66\% RadixCache hits, cuts TTFT (unconfounded 2.94$\times$/call; 4.66$\times$ raw cumulative), and exposes cold local tools as 75.3\%--77.2\% of residual wall time across 34/34 WebGL-verified deliveries.
Complete experimental protocols, accounting definitions, harness gating rules, serving-patch designs, and per-run aggregate metrics are documented in the paper and appendices; internal agent tooling and raw execution traces are not publicly released.

\section{Study Design, Accounting Hygiene, and Confounder Audit}
\label{sec:methodology}

\subsection{Corpus, Semantic Taxonomy, and Unified Accounting}
Our 34-run evaluation corpus (all 34/34 passing our offline headless-WebGL gate, \S\ref{sec:discussion}) spans three complementary studies.
First, a \textbf{21-run longitudinal five-era corpus} (hardware-GPU macOS laptop, spanning 1017 and 1214; exact trace counts in Appendix~\ref{app:scaffolding}) tracks our harness from Era~1 legacy heavy skills and cold Chromium (up to 94 inline images) through Era~2 zero main images and Era~3 Vite Hot Module Replacement (HMR) with persistent Chromium and $3\times 2$ contact sheets.
It culminates in Era~4 prewarmed HMR with low-effort vision subagents, Era~5 1214 bare control (Bare-Laptop), and a three-step identical-prompt ablation (Obs-Gap $\to$ Soft-Rule $\to$ Hard-Lock).
Second, a \textbf{9+2 controlled speed-tier matrix} runs inside one Linux CPU software-WebGL (SwiftShader) container against 1214 (temperature $\tau{=}1.0$, $\mathrm{top\_p}{=}1.0$, zero cross-run concurrency, clean prompts).
Using a calibrated SSE token-bucket proxy at 50, 250, and native ($\sim$1.3--1.6k~tok/s) tiers, it evaluates four harness configurations---\textbf{Bare}, \textbf{Legacy-Skill}, \textbf{HMR-NoSkill}, and \textbf{Warm-HMR}---plus two non-visual edit controls.
Third, \textbf{2 Post-Patch silicon A/B runs} (Post-Patch-Bare, Post-Patch-Legacy) repeat the same container after deploying our lossless SGLang fix.
Semantic labels map 1:1 to run IDs, stack codes, prompt hashes, and proxy calibrations in Appendix~\ref{app:scaffolding}.

\paragraph{Harness \& Terminology Primer.}
All runs serve two consecutive weight snapshots (1017/1214) of DeepSeek-V4.1-Flash on an 8-GPU TP8+EP1 native SGLang engine with lossless speculative decoding.
Here \emph{Turn-1} denotes the user's initial end-to-end task prompt (65--290 LLM requests), while \emph{call}/\emph{step} denotes one LLM request.
\textbf{Legacy-Skill} runs cold full builds, heavy audit/screenshot scripts, and \texttt{apply\_patch} edit loops without persistent browser state.
\textbf{Warm-HMR} keeps a persistent \texttt{serve.mjs} Vite dev server (with a \texttt{/run} debug endpoint) and Chromium daemon alive, pairing a deterministic smoke gate with a three-round visual-review budget via stateless vision subagents.

Re-parsing every \texttt{.zstd} event stream eliminates three distortions: slicing strictly to Turn~1 strips post-delivery debrief turns (nearly halving Era-1 mean time in Table~\ref{tab:eras}); prompt hashing separates clean-scene prompts from historical meta-budget and workflow-hinted prompts (counts in Appendix~\ref{app:scaffolding}); and separating \texttt{wait\_agent} from local I/O enforces a single \emph{mutually exclusive main-track critical-path partition} across Tables~\ref{tab:confounders}--\ref{tab:post_tier2} (and Figures~\ref{fig:migration}, \ref{fig:phase}):
\begin{align}
  T_{\text{Turn1}} &= T_{\text{TTFT}} + T_{\text{dec}} + T_{\text{WaitAgent}} + T_{\text{LocalTool}} + T_{\text{Fail/Gap}}, \label{eq:decomp} \\
  v_{\text{dec}} &= \frac{N_{\text{out}}}{T_{\text{dec}}}, \qquad
  v_{\text{eff}} = \frac{N_{\text{out}}}{T_{\text{wall}}}, \qquad
  v_{\text{code}} = \frac{N_{\text{kept\_code}}}{T_{\text{wall}}}. \label{eq:rates}
\end{align}
Here $T_{\text{dec}}$ captures main-session streaming decode (including proxy-paced trailing chunks on throttled tiers), while overlapping concurrent subagent LLM time is reported separately and \emph{never subtracted from} $T_{\text{LocalTool}}$.
The three rates distinguish streaming decode ($v_{\text{dec}}$: main-track $v_{\text{dec}}^{\text{main}}$ in Table~\ref{tab:confounders} vs.\ proxy all-call $v_{\text{dec}}^{\text{all}}$ in Tables~\ref{tab:surgical}--\ref{tab:post_tier2}), end-to-end effective output ($v_{\text{eff}}$), and open-loop retained JS delivery ($v_{\text{code}}$, Appendix~\ref{app:fasthtml}).

\subsection{Snapshot Confounder Audit: Legacy Harnesses Trail Bare Execution}
\label{sec:confounders}

\begin{table}[t]
  \centering
  \caption{Confounder-clean Turn-1 comparison across snapshots (1017 vs.\ 1214) and true skill regimes under unified main-track Eq.~\eqref{eq:decomp} accounting. Legacy heavy skills impose a $\sim$2.5$\times$ penalty over unpatched bare runs and remain 1.29$\times$ slower even after eliminating server multimodal cliffs (Table~\ref{tab:post_tier2}). True bare 1017 matched 1214's decode speed (1,598.9~tok/s) with only 8.8\% LLM time.}
  \label{tab:confounders}
  \footnotesize
  \setlength{\tabcolsep}{3.2pt}
  \begin{tabularx}{\linewidth}{@{}>{\raggedright\arraybackslash}X r r r r r r@{}}
    \toprule
    \textbf{Metric (Strict Turn-1, Eq.~\ref{eq:decomp})} & \makecell[r]{\textbf{Bare-1017}$^{\ddagger}$\\1017 bare$^{\ast}$} & \makecell[r]{\textbf{Legacy-1017}\\Era-1 (3 runs)} & \makecell[r]{\textbf{Legacy-Skill}$^{\dagger}$\\1214+leg.} & \makecell[r]{\textbf{Prewarm-Lap.}\\1214+Vite} & \makecell[r]{\textbf{Bare-Laptop}\\1214 bare} & \makecell[r]{\textbf{Bare-Tram}\\1214 bare} \\
    \midrule
    Active Turn-1 Wall Time      & 55.58m & 41.67m & 40.10m & 10.05m & \textbf{15.64m} & 16.77m \\
    Main LLM Time (TTFT+Dec)    & \textbf{4.87m} (8.8\%) & 17.67m (42.4\%) & 16.83m (42.0\%) & 6.25m (62.1\%) & 9.22m (59.0\%) & 7.71m (46.0\%) \\
    \quad Main TTFT / Decode     & 2.30m / 2.57m & 14.38m / 3.29m & 12.94m / 3.89m & 2.88m / 3.36m & 6.46m / 2.76m & 4.86m / 2.85m \\
    Subagent Wait (\texttt{wait\_agent}) & --- & 0.82m (2.0\%) & 0.40m (1.0\%) & 0.59m (5.9\%) & --- & --- \\
    Pure Local Tool Wall Time    & 50.67m (91.2\%) & 23.04m (55.3\%) & 22.75m (56.7\%) & 3.15m (31.3\%) & 6.38m (40.8\%) & 8.96m (53.4\%) \\
    Weighted Decode $v_{\text{dec}}^{\text{main}}$ (tok/s) & 1,598.9 & 1,360 & 1,498$^{\dagger}$ & 1,530 & 1,594.1 & 1,559.0 \\
    Main \texttt{read\_image} (err) & 0$^{\ast}$ (cfg err) & 83.7 (19--59) & 65 (2) & 0 (0) & 50 (0) & 44 (0) \\
    Mean Browser Shot Latency    & 38.6s (51$\times$) & 10--51s & 17.3s (52$\times$) & --- (HMR) & 4.56s (30$\times$) & 9.98s (51$\times$) \\
    Reasoning Char\% / \texttt{apply\_patch} & 68.9\% / 0 & 72.6\% / 0 & 61.5\% / 42 & 64.5\% / 49 & 61.9\% / 0 & 67.0\% / 0 \\
    Offline WebGL Gate           & 772KB (34 shaders; aux.) & 794KB PASS & 895KB PASS & 889KB PASS & 679KB PASS & 799KB PASS \\
    \bottomrule
  \end{tabularx}
  \vspace{2pt}
  \raggedright\scriptsize $^{\ast}$Missing image-input config + host overload (timeline in Appendix~\ref{app:scaffolding}). $^{\ddagger}$Auxiliary confounder control outside the 34-run set. $^{\dagger}$Main-track critical-path decode $v_{\text{dec}}^{\text{main}}$ (3.89m incl.\ 4.5s stream tail; 1,498~tok/s on active chunks); 2 concurrent subagents ran off-critical-path (1.52m cum.\ dec + 1.78m cum.\ TTFT; proxy all-call 290-req aggregate $v_{\text{dec}}^{\text{all}}$: 1,296.8~tok/s across 5.29m dec, Tables~\ref{tab:surgical}--\ref{tab:post_tier2}).
\end{table}

Early logs created an illusion that snapshot 1214 was inherently much faster than bare 1017; auditing skill payloads and host telemetry refutes this via three confounders (Table~\ref{tab:confounders}; detailed troubleshooting timeline in Appendix~\ref{app:scaffolding}).
First, early Era-1 runs (Legacy-1017) loaded our legacy heavy skill, whereas the first 1214 session (Prewarm-Lap.) silently inherited the Era-4 Vite~HMR skill via a preset override; applying our legacy heavy skill to 1214 (Legacy-Skill) matches Legacy-1017 and trails unpatched bare 1214 (Bare-Laptop and Bare-Tram) by $\sim$2.5$\times$.
Even on the exact same container, server, and task after eliminating server multimodal cliffs (\S\ref{sec:rq4}, Table~\ref{tab:post_tier2}), Post-Patch-Legacy remains 1.29$\times$ slower than Post-Patch-Bare, establishing a first-order systems finding: \emph{a poorly engineered heavy harness can perform substantially worse than no harness at all}.

Second, the sole true bare 1017 run (Bare-1017, Table~\ref{tab:confounders}) matched 1214's decode speed with under a tenth of wall time in LLM calls; 85\%--90\% of its extra wall time stemmed from a missing image-input declaration and severe host overload (Appendix~\ref{app:scaffolding}).
Third, true 1214 improvements narrow to tighter reasoning share, lighter shaders, and batched image reads, while bare \texttt{apply\_patch} remains zero and mature tool issuance stays nearly serial (exact rates in Appendix~\ref{app:scaffolding}).

\section{RQ1: Bottleneck Migration and Decode-Speed \texorpdfstring{$\bm{\times}$}{x} Harness Phase Transition}
\label{sec:rq1}

\subsection{Longitudinal Migration and Analytical Amdahl Knees}
Across our 21 longitudinal runs, raw decoding remains a minor term until every non-decode wall is removed (Table~\ref{tab:eras}, Figure~\ref{fig:migration}).
In Era~1, main decode stays below a tenth of wall time (and under a fifth even on Bare-Laptop, where inline images and cold tools dominate).
Eliminating main images alone in Era~2 slashes TTFT by 86.6\% on the clean zero-image run, yet wall time stalls past 12~min as cold builds take over.
Only full-stack co-design---stateless low-effort vision subagents, prewarmed Vite~HMR, persistent Chromium, $3\times 2$ contact sheets, and hard-locks---compresses local tools below a third of wall time and hands over half of wall time back to LLM execution.

\begin{table}[t]
  \centering
  \caption{Cleaned Turn-1 delivery time and mutually exclusive Eq.~\eqref{eq:decomp} critical-path shares across our 21 longitudinal sessions.}
  \label{tab:eras}
  \footnotesize
  \setlength{\tabcolsep}{4.5pt}
  \begin{tabularx}{\linewidth}{@{}>{\raggedright\arraybackslash}X r r r r r r r r@{}}
    \toprule
    \textbf{Era} & \textbf{Runs} & \makecell[r]{\textbf{Raw}\\(m)} & \makecell[r]{\textbf{Turn-1}\\(m)} & \makecell[r]{\textbf{Range}\\(m)} & \makecell[r]{\textbf{TTFT}\\(\%)} & \makecell[r]{\textbf{Dec.}\\(\%)} & \makecell[r]{\textbf{Sub.}\\(\%)} & \makecell[r]{\textbf{Tool}\\(\%)} \\
    \midrule
    Era~1: Legacy Heavy Skill  & 8 & 50.14 & 27.06 & 11.10--50.85 & 25.8\% & 8.6\%  & 12.5\% & 52.8\% \\
    Era~2: Zero Main Images    & 2 & 12.49 & 12.49 & 12.31--12.67 & 23.1\% & 15.9\% &  4.9\% & 55.8\% \\
    Era~3: Warm-HMR Refactor   & 3 &  9.14 &  9.14 &  7.34--10.80 & 11.3\% & 34.2\% &  2.9\% & 51.2\% \\
    Era~4: Prewarmed HMR       & 3 &  4.33 & \textbf{4.33} & 2.61--6.41 & 13.2\% & \textbf{49.2\%} & 5.9\% & 31.2\% \\
    Era~5: 1214 (All 5)       & 5 &  8.91 &  8.91 &  3.55--15.64 & 25.7\% & 31.8\% &  5.1\% & 36.8\% \\
    \midrule
    \quad Bare-Laptop (Clean)   & 1 & 15.64 & 15.64 & --- & 41.3\% & 17.7\% & 0.0\% & 40.8\% \\
    \quad Hard-Lock (Bundled)   & 1 &  3.55 & \textbf{3.55} & --- & 19.3\% & 42.2\% & 9.6\% & 28.2\% \\
    \bottomrule
  \end{tabularx}
  \vspace{2pt}
  \raggedright\scriptsize Weighted decode spans 849--1,682~tok/s; the omitted 0.3\%--0.6\% residual in each row is Fail/Gap.
\end{table}

\begin{figure}[t]
  \centering
  \includegraphics[width=0.92\textwidth]{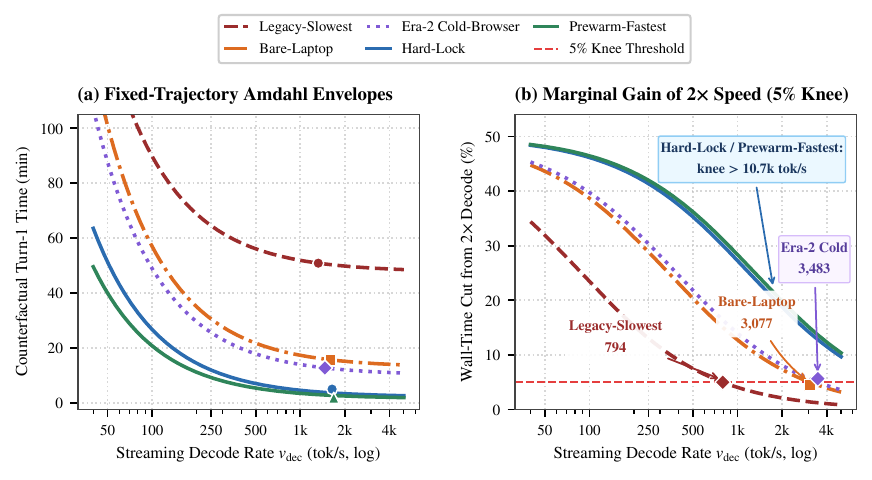}
  \caption{Fixed-trajectory analytical Amdahl envelopes derived from per-step Turn-1 measurements (dots mark native runs). Legacy and bare harnesses saturate their 5\% diminishing-returns knee $v_{5\%}$ below 3.5k~tok/s, whereas Hard-Lock and Prewarm-Fastest push $v_{5\%}$ past 10.7k~tok/s.}
  \label{fig:amdahl}
\end{figure}

Holding non-decode latency $T_{\text{non-dec}} = T_{\text{Turn1}} - T_{\text{dec}}$ and output volume $N_{\text{out}}$ fixed, Amdahl's Law~\citep{amdahl1967} defines the 5\% diminishing-returns knee $v_{5\%}$, above which doubling decode speed saves $<$5\% wall time:
\begin{equation}
  T(v) = T_{\text{non-dec}} + \frac{N_{\text{out}}}{v}, \qquad
  v_{5\%} = \frac{9 N_{\text{out}}}{T_{\text{non-dec}}}.
  \label{eq:amdahl}
\end{equation}
Figure~\ref{fig:amdahl} shows $v_{5\%}$ saturating below 800~tok/s on Legacy-Slowest and around 3.1k--3.5k~tok/s on bare and cold-browser runs, whereas compressing $T_{\text{non-dec}}$ by nearly an order of magnitude on Hard-Lock and Prewarm-Fastest pushes $v_{5\%}$ past 10.7k~tok/s (exact knee values in Appendix~\ref{app:scaffolding}).

\subsection{Controlled Speed-Tier Sweep and Task-Boundary Controls}
\begin{figure}[t]
  \centering
  \includegraphics[width=0.90\textwidth]{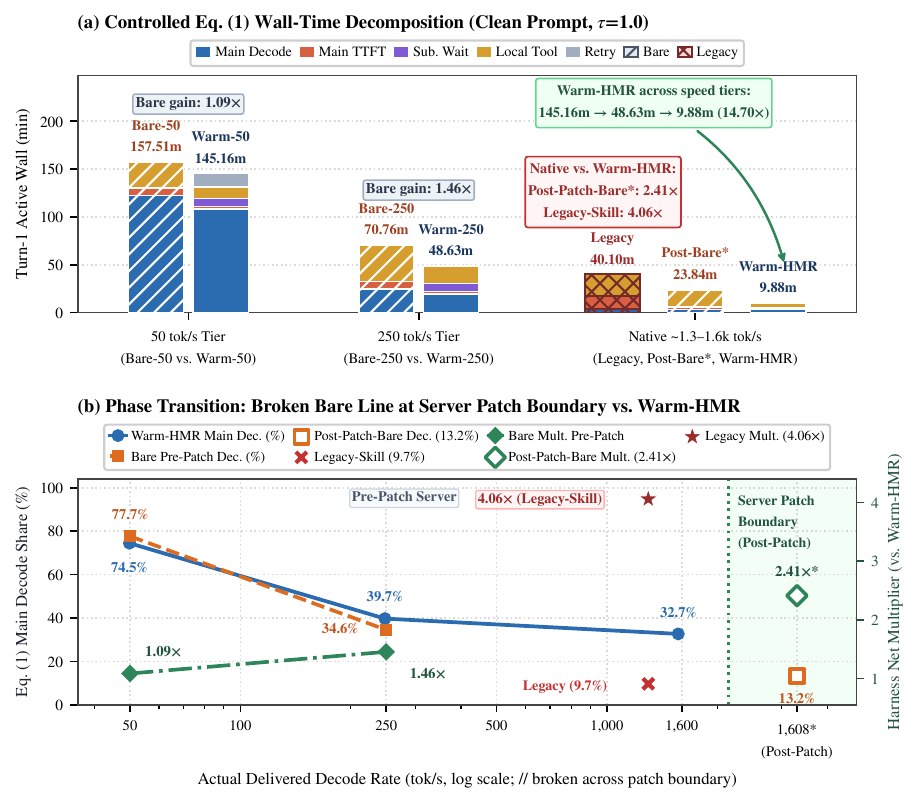}
  \caption{Empirical Decode-Speed $\times$ Harness phase transition across 50, 250, and native tiers (clean prompts, $\tau{=}1.0$) under unified Eq.~\eqref{eq:decomp} accounting. (a)~Warm-HMR scales 14.70$\times$ across tiers, whereas native bare (anchored conservatively at Post-Patch-Bare$^{\ast}$) and Legacy-Skill stall behind non-decode walls. (b)~Bare decode share collapses across the vertical Server Patch Boundary while Warm-HMR sustains LLM dominance, widening the bare-vs.-warm gap to 2.41$\times$.}
  \label{fig:phase}
\end{figure}

Two non-visual code-edit controls under bare native execution---converting day lighting to rain (16.99~s, 1,544~tok/s) and fixing a black orbit camera (9.05~s, 1,355~tok/s)---passed our offline WebGL gate on the first try without launching a browser, proving that fast tokens suffice for single-pass edits while the harness wall arises inside iterative visual-QA loops.
We then ran all 9 full-scene cells of our controlled speed-tier matrix to completion (9/9~PASS, Table~\ref{tab:surgical} and Figure~\ref{fig:phase}), strictly separating bare zero-skill (\textbf{Bare}) from legacy heavy-skill (\textbf{Legacy-Skill}) arms under unified Eq.~\eqref{eq:decomp} main-track accounting.
Controlled Warm-HMR (9.88~min) exceeds longitudinal Hard-Lock (3.55~min) by experimental design: clean prompt without workflow hints, Linux CPU SwiftShader rendering, and a deeper 96-call / 365.5K-token trajectory (Appendix~\ref{app:scaffolding}).

\begin{table}[t]
  \centering
  \caption{Controlled 9-run speed-tier matrix (9/9~PASS, clean prompts, $\tau{=}1.0$, $\mathrm{top\_p}{=}1.0$), lightweight edit controls, and same-container Post-Patch-Bare anchor (\S\ref{sec:rq4}). All wall-time shares use unified Eq.~\eqref{eq:decomp} main-track mutually exclusive accounting (zero subagent double-subtraction; concurrent subagent LLM time is footnoted). Proxy all-call $v_{\text{dec}}^{\text{all}}$ contrasts starkly with end-to-end $v_{\text{eff}}$ (Eq.~\eqref{eq:rates}).}
  \label{tab:surgical}
  \scriptsize
  \setlength{\tabcolsep}{2.6pt}
  \begin{tabularx}{\linewidth}{@{}>{\raggedright\arraybackslash}X l l r r r r r r r r r r@{}}
    \toprule
    \textbf{Condition} & \textbf{Task} & \textbf{Tier} & \makecell[r]{\textbf{Wall}\\(m)} & \makecell[r]{$\bm{v_{\text{dec}}^{\text{all}}}$\\(tok/s)} & \makecell[r]{$\bm{v_{\text{eff}}}$\\(tok/s)} & \makecell[r]{\textbf{Dec}\\(\%)} & \makecell[r]{\textbf{TTFT}\\(\%)} & \makecell[r]{\textbf{Wait}\\(\%)} & \makecell[r]{\textbf{Tool}\\(\%)} & \textbf{Img} & \makecell[r]{\textbf{HMR/}\\\textbf{Bld}} & \textbf{Playw.} \\
    \midrule
    Edit-Rain & edit & nat & 0.28 & 1,544 & --- & --- & --- & --- & --- & 0 & 0 / 0 & 0 \\
    Edit-Orbit & edit & nat & 0.15 & 1,355 & --- & --- & --- & --- & --- & 0 & 0 / 0 & 0 \\
    \midrule
    Warm-HMR$^{\S}$ & konbini & nat & \textbf{9.88} & 1,565.7 & \textbf{616.7} & \textbf{32.7\%} & 12.6\% & 3.7\% & 50.2\% & \textbf{0} & 12 / 1 & 2 \\
    Post-Patch-Bare$^{\ddagger}$ & konbini & nat (Post-Fix) & 23.84 & 1,608.0 & 212.2 & 13.2\% & 11.1\% & 0.0\% & 75.3\% & 46 & 0 / --- & --- \\
    Legacy-Skill$^{\S}$ & konbini & nat & 40.10 & 1,296.8 & 171.1 & 9.7\% & 32.3\% & 1.0\% & 56.7\% & 65 & 0 / 33 & 55 \\
    HMR-NoSkill & konbini & nat & 16.16 & 1,568.7 & 268.8 & 17.3\% & 23.2\% & 0.0\% & 58.9\% & 35 & 3 / 17 & 11 \\
    \midrule
    Bare-Tram & tram & nat & \textbf{16.77} & 1,555.9 & 262.6 & 17.0\% & 29.0\% & 0.0\% & 53.4\% & 44 & 0 / 26 & 29 \\
    Warm-HMR-Tram$^{\S}$ & tram & nat & 18.79 & 1,516.7 & 239.1 & 13.8\% & 18.4\% & 0.0\% & 67.3\% & 31$^{\dagger}$ & 3 / 39$^{\dagger}$ & 25 \\
    \midrule
    Warm-HMR-50$^{\S\P}$ & konbini & 50  & 145.16 & 49.8  & 40.3  & 74.5\% & 1.7\% & 5.9\% & 8.4\% & 14 & 22 / 13 & 12 \\
    Warm-HMR-250$^{\S\ast}$ & konbini & 250 &  48.63 & 248.0 & 143.9 & 39.7\% & 5.2\% & 17.0\% & 37.9\% & 16 & 22 / 3 & 21 \\
    Bare-250 & konbini & 250 &  70.76 & 249.7 & 86.4  & 34.6\% & 11.5\% & 0.0\% & 53.8\% & 63 & 0 / 35 & 56 \\
    Bare-50 & konbini & 50  & 157.51 & 50.0  & 38.8  & 77.7\% & 5.1\% & 0.0\% & 17.2\% & 52 & 0 / 33 & 53 \\
    \bottomrule
  \end{tabularx}
  \vspace{2pt}
  \raggedright\scriptsize All rows pass our offline WebGL gate (100\% PASS; $^{\ast}$verified on bundled standalone HTML, Appendix~\ref{app:scaffolding}). Playw.\ = Playwright scripts; ratios use unrounded seconds. $^{\dagger}$Unseen tram drift: 31 inline images, 39 full builds. $^{\ddagger}$Post-Patch bare anchor (46 images, 0 subagents; macOS bare: 15.64m; Bld/Playw.\ are --- as archived summary omitted per-tool counts, while total tool time 75.3\% is fully recorded). $^{\S}$Off-critical-path concurrent subagent cumulative LLM (dec + TTFT): Warm-HMR (3 sub: 0.68m + 0.06m), Legacy-Skill (2 sub: 1.52m + 1.78m), Warm-HMR-Tram (1 sub: 0.40m + 0.02m), Warm-HMR-50 (2 sub: 9.46m + 0.03m), Warm-HMR-250 (3 sub: 8.89m + 0.07m). $^{\P}$Includes 9.4\% (13.59m) single aborted Step-16 decode retry (Main Dec+Wait = 80.4\%, incl.\ retry = 89.8\%); other rows have 0.1\%--0.8\% Fail/Gap.
\end{table}

Figure~\ref{fig:phase} establishes our central empirical law: \emph{harness engineering and inference acceleration are super-additive complements separated by a sharp phase boundary near 250~tok/s}.

\paragraph{At 50~tok/s (Decode-Bound Regime).}
Both Bare and Warm-HMR are overwhelmingly decode-bound (Table~\ref{tab:surgical}): main decode plus subagent wait accounts for nearly four-fifths of wall time on both arms, so modern tooling saves only 1.09$\times$.
This explains why harness overhead remained invisible in the low-speed API era.

\paragraph{At 250~tok/s (Phase-Transition Onset).}
Bare decode share drops by more than half as cold full builds and Playwright scripts expand past half of wall time, whereas Warm-HMR replaces most cold builds with incremental HMR cycles and keeps LLM execution dominant, widening the bare-vs.-warm gap to 1.46$\times$.

\paragraph{At Native $>$1,500~tok/s (Full-Stack Divergence).}
Warm-HMR scales 14.70$\times$ from 50 to 1,566~tok/s (incl.\ reduced trajectory leakage/retries; $\sim$13.3$\times$ excl.\ the aborted retry), holding zero main images and sustaining high end-to-end throughput ($v_{\text{eff}}{=}616.7$~tok/s).
Because no unpatched same-container bare convenience-store run was collected, Figure~\ref{fig:phase}b explicitly breaks the pre-patch bare curve at a vertical Server Patch Boundary and anchors native bare conservatively on Post-Patch-Bare: even without server TTFT cliffs, bare decode collapses to 13.2\% while cold tools dominate, widening the bare-vs.-warm gap to 2.41$\times$ (1.58$\times$ even vs.\ macOS GPU Bare-Laptop).
As an anti-pattern upper bound, pre-patch Legacy-Skill stalls 4.06$\times$ behind Warm-HMR ($v_{\text{eff}}{=}171.1$~tok/s), while keeping HMR tools without skill guidance (HMR-NoSkill) still forfeits 1.64$\times$ by reverting to inline images and cold builds.

\section{RQ2: Policy Drift, Prompt Lawyering, and Bundled Capability Hard-Locks}
\label{sec:rq2}

Legacy heavy skills trail bare runs by 1.29$\times$--2.5$\times$ (\S\ref{sec:confounders}, Table~\ref{tab:post_tier2}) by mandating cold full builds and multi-round audit and screenshot scripts on every iteration: Legacy-Skill triggers 33 builds, 55 Playwright runs, and 65 inline images (22.75~min tools; 23.75 vs.\ 17.95~min post-patch), compounding pre-patch misses and leaving a 1.29$\times$ tool tax.
Replacing heavy scripts with lighter soft prose rules, however, exposes a second failure mode.

\subsection{Out-of-Distribution Policy Drift on the Unseen Tram-Station Scene}
Soft prose skill instructions degrade under task distribution shift.
On the unseen \texttt{tram}-station scene inside our Linux SwiftShader container, Warm-HMR-Tram trailed zero-skill Bare-Tram by 2.02~min (Table~\ref{tab:surgical}).
Whereas Warm-HMR obeyed its skill on the in-distribution convenience-store (\texttt{konbini}) task, on the unseen \texttt{tram} task it reverted to dozens of inline \texttt{read\_image} calls, cold full builds, and custom Playwright scripts (only 3 HMR cycles), pushing local tool share to 67.3\% and dropping RadixCache hits to 67.5\%.
Even in-distribution throttled runs (Warm-HMR-50/250) leaked inline reads and custom scripts, showing that soft prose cannot reliably hold strong reasoning policies on the fast path.

\subsection{In-Distribution Convenience-Store Dissection: Prompt Lawyering and Bundled Hard-Locks}
\begin{figure}[t]
  \centering
  \includegraphics[width=0.92\textwidth]{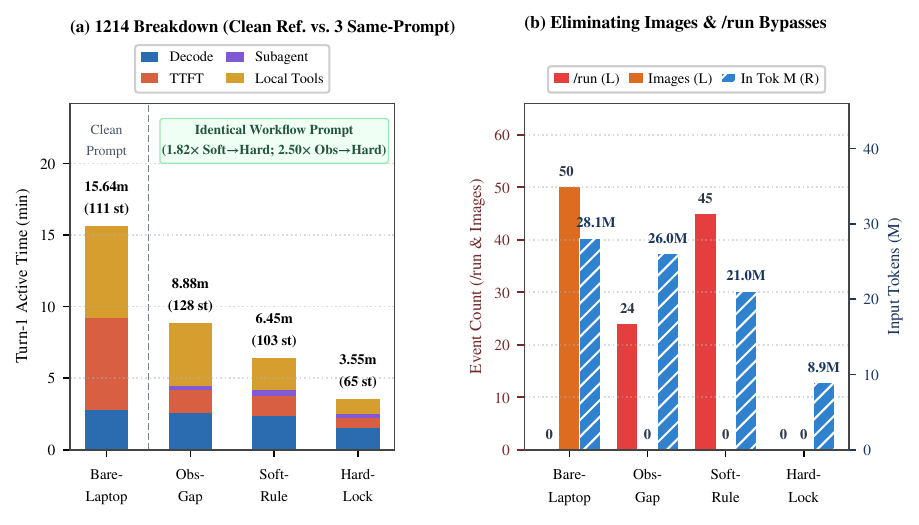}
  \caption{Mechanism isolation across four 1214 macOS convenience-store sessions: clean-scene Bare-Laptop is separated by a dashed line from three identical workflow-hinted runs (prompt hashes in Table~\ref{tab:run_map}). (a)~Deploying our bundled Hard-Lock intervention (HTTP~403 gating on \texttt{/run} + free smoke failures) yields a 1.82$\times$ identical-prompt speedup over Soft-Rule. (b)~Bypass probes and main images drop to zero while input token volume falls by over two-thirds.}
  \label{fig:hardlock}
\end{figure}

To dissect why soft rules fail, three longitudinal 1214 sessions ran the \emph{exact same workflow-hinted prompt} on the in-distribution convenience-store (\texttt{konbini}) task on macOS (Figure~\ref{fig:hardlock}; Bare-Laptop on the clean-scene prompt provides an unguided reference).

\paragraph{1. Observability Gaps (Obs-Gap, 8.88~min).}
When a later load overwrote the last HMR error field, the agent could not diagnose a river mount failure and searched for a loophole at Step~42 ($t{=}156.6$~s):
\emph{``Skill says `NEVER call curl localhost:\allowbreak <servePort>/run to export custom PNGs/\allowbreak crops/\allowbreak time-sheets'. It doesn't forbid eval diagnostics.''}
It inspected harness scripts, fired 24 \texttt{/run} probes, and ran dynamic \texttt{import(...?diag=...)} queries that cloned Vite's module graph.

\paragraph{2. Prompt Lawyering and Budget Anxiety (Soft-Rule, 6.45~min).}
Retaining per-part errors closed the blind spot, yet a deterministic smoke failure still deducted one of three visual-review rounds.
At Steps~28--29 ($t{=}144$~s), the model engaged in literal \emph{Prompt Lawyering}:
\emph{``Skill says check only for visual verification and never use curl /run to export custom PNGs. Could call serve.mjs eval for numeric diagnostics... Skill said don't read harness scripts first, but now maybe not forbidden.''}
To save one 3-second check, it fired 45 slow \texttt{/run} probes.

\paragraph{3. Bundled Hard-Lock + Free Smoke-Fail Budget (Hard-Lock, 3.55~min).}
A \emph{bundled two-part structural intervention} resolved both failures: (i)~launching the harness server with physical HTTP~403 gating on \texttt{/run}, and (ii)~making deterministic smoke failures budget-free.
At Step~14 ($t{=}64.6$~s), the agent immediately reasoned \emph{``Smoke fail free, fix error''}, made 0 \texttt{/run} bypasses, and converged in 65 steps (3.55~min).
Because both controls shipped together, we attribute the identical-prompt speedups---1.82$\times$ over Soft-Rule and 2.50$\times$ over Obs-Gap---to this bundled intervention rather than HTTP~403 alone.
Against Bare-Laptop (same macOS host, clean-scene vs.\ workflow-hinted prompt), Hard-Lock reflects a 4.40$\times$ cross-prompt full-stack contrast ($-$68.4\% input tokens; 9.4$\times$ lower TTFT; exact token counts in Appendix~\ref{app:scaffolding}).
This ablation holds on the in-distribution \texttt{konbini} scene; testing bundled hard-locks on unseen scenes such as \texttt{tram} (\S\ref{sec:rq2}.1) remains future work.

\section{RQ3: White-Box Serving Forensics of the Multimodal Cliff}
\label{sec:rq3}

\begin{figure}[t]
  \centering
  \includegraphics[width=0.90\textwidth]{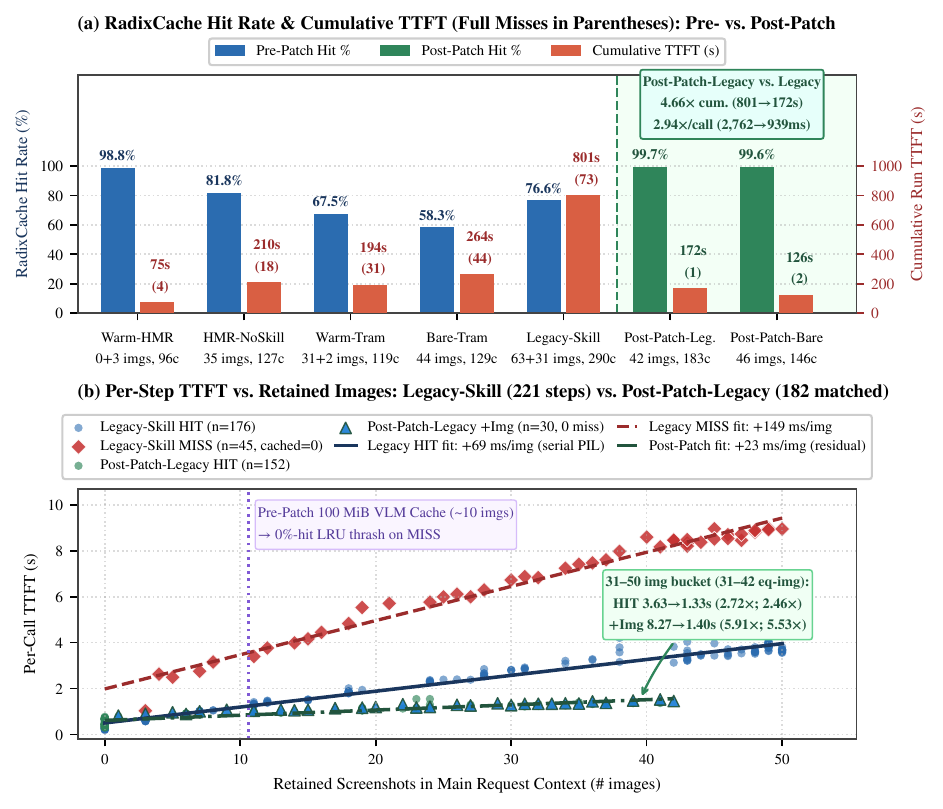}
  \caption{White-box forensics of the Multimodal Context-Isolation Cliff and Post-Patch silicon validation. (a)~Inline screenshots collapse RadixCache hits and inflate cumulative proxy TTFT, whereas our two-stage fix restores 99.66\% hits and cuts per-call TTFT 2.94$\times$ (4.66$\times$ raw cumulative). (b)~Per-step TTFT vs.\ retained screenshots confirms zero multi-image misses post-patch and sharply flattens both cache-HIT and image-append slopes.}
  \label{fig:cliff}
\end{figure}

In our controlled sweep, inline main-context screenshots inflicted a severe serving cliff: across 290 proxy calls carrying 63 main plus 31 subagent images, Legacy-Skill suffered a 10.6$\times$ cumulative proxy TTFT surge over Warm-HMR (801.0 vs.\ 75.3~s) and a $-$17.2\% proxy-aggregated decode drop (1,296.8 vs.\ 1,565.7~tok/s).
Client attachment audits confirmed 100\% byte-identical screenshots across calls, ruling out client re-encoding; we therefore inspected the live SGLang engine and logs (exact paths in Appendix~\ref{app:scaffolding}).

\subsection{Three Coupled Causes of the \texorpdfstring{10.6\texttimes}{10.6x} TTFT Explosion}
Server prefill logs expose true RadixCache hit rates (Figure~\ref{fig:cliff}a).
Zero-image Warm-HMR sustained nearly 99\% hits (recomputing just 0.30M of 24.95M tokens), whereas inline-image runs dropped to 58\%--82\%, triggering 18--73 full prefix misses ($\ge$20K tokens) and wasting 17.55M prefill tokens in Legacy-Skill alone (per-run breakdown in Appendix~\ref{app:scaffolding}).
White-box inspection isolates three coupled causes (Figure~\ref{fig:cliff}b):
\begin{enumerate}[leftmargin=*,itemsep=1.5pt,topsep=3pt]
  \item \textbf{Cause~A --- Root-Level Full-Image-List Prefix-Salt Invalidation.}
  The scheduler hashes the \emph{entire ordered tuple of request images} into the RadixCache root salt (\texttt{sglang-mm-v1:<digest>}).
  Appending one screenshot---or offloading 10 old ones---mutates \texttt{cache\_salt} and forces a 100\% RadixCache miss from Token~0 (\texttt{cached=0}).
  Across all 221 main-session steps of Legacy-Skill, ``image set changed $\iff$ \texttt{cached==0}'' held with 100.0\% fidelity.
  \item \textbf{Cause~B --- Serial CPU PIL Preprocessing on Cache-HIT Calls (53\% of TTFT).}
  Even on image-unchanged main calls (99.9\% RadixCache hit), TTFT climbed linearly at $\sim$72~ms/img (3.2--3.9~s/call at peak image counts; bucket table in Appendix~\ref{app:scaffolding}) because PIL bypassed the preprocess cache and ran \texttt{cpu\_patchify} serially before GPU prefill.
  \item \textbf{Cause~C --- 100~MiB Vision-Language Model (VLM) Embedding Cache LRU Thrashing.}
  Each full-resolution screenshot occupies $\sim$9.4~MiB of BF16 visual embeddings (derivation in Appendix~\ref{app:scaffolding}), so the default 100~MiB VLM cache holds at most $\sim$10 screenshots.
  Whenever Cause~A forces a full miss past that capacity, sequential index-0 scanning causes 0\%-hit LRU thrashing and full GPU ViT+Aligner recomputation up to $\sim$9~s peak TTFT.
\end{enumerate}

\subsection{Exclusive \texorpdfstring{$\mathrm{BS}{=}1$}{BS=1} Decode Incurs Zero Image Penalty}
\begin{table}[t]
  \centering
  \caption{Proxy all-call $v_{\text{dec}}^{\text{all}}$ decomposed into exclusive $\mathrm{BS}{=}1$ vs.\ concurrent $\mathrm{BS}{>}1$ decode across controlled native runs. Strict $\mathrm{BS}{=}1$ eliminates any image-count penalty within matched context buckets, attributing the apparent Legacy-Skill drop primarily to concurrent $\mathrm{BS}{>}1$ re-prefill preemption.}
  \label{tab:decode}
  \footnotesize
  \setlength{\tabcolsep}{3.0pt}
  \begin{tabularx}{\linewidth}{@{}>{\raggedright\arraybackslash}X r r r c c@{}}
    \toprule
    \makecell[l]{\textbf{Condition}\\\textbf{(Main+Sub Imgs)}} & \makecell[r]{$\bm{v_{\text{dec}}^{\text{all}}}$\\(tok/s)} & \makecell[r]{\textbf{Strict $\mathbf{BS{=}1}$}\\(tok/s; calls/s)} & \makecell[r]{\textbf{Conc.\ $\mathbf{BS{>}1}$}\\(tok/s; calls/s/\%)} & \makecell[c]{\textbf{128--256K $\mathbf{BS{=}1}$}\\(all/code/think)} & \makecell[c]{\textbf{350--500K $\mathbf{BS{=}1}$}\\(all/code/think)} \\
    \midrule
    Warm-HMR (0+3)     & 1,565.7 & \textbf{1,627.2} (85 / 205.9s)  & 1,106.1 (11 / 27.6s / 11.8\%) & 2,063 / 2,375 / 1,363 & 1,405 / 1,550 / 1,250 \\
    HMR-NoSkill (35+0) & 1,568.7 & 1,568.9 (126 / 166.1s) &   507.6 (1 / 0.02s / 0.0\%)   & 1,711 / 1,981 / 1,294 & 1,327 / 1,385 / 1,271 \\
    Bare-Tram (44+0)   & 1,555.9 & 1,557.0 (128 / 169.7s) &    64.1 (1 / 0.12s / 0.1\%)   & 1,621 / 2,442 / 1,248 & --- \\
    Warm-HMR-Tram (31+2) & 1,516.7 & 1,619.9 (112 / 152.9s) & 881.6 (7 / 24.8s / 14.0\%)  & 1,688 / 2,488 / 1,381 & --- \\
    Legacy-Skill (63+31) & 1,296.8 & \textbf{1,540.1} (224 / 224.0s) & \textbf{713.0} (66 / 93.4s / 29.4\%) & 1,712 / 1,984 / 1,299 & 1,408 / 1,740 / 1,314 \\
    \bottomrule
  \end{tabularx}
\end{table}

Table~\ref{tab:decode} resolves Legacy-Skill's apparent decode drop and proves \emph{images impose zero $\mathrm{BS}{=}1$ decode penalty}.
Concurrent $\mathrm{BS}{>}1$ overlap between the main session and image-heavy subagents explains $\sim$74\% of the gap below Warm-HMR's exclusive $\mathrm{BS}{=}1$ rate, as large Cause-A re-prefills preempt concurrent decoding.
Under exclusive $\mathrm{BS}{=}1$, image-heavy Legacy-Skill recovers and matches or exceeds zero-image Warm-HMR within matched context buckets.
The $\sim$26\% residual reflects non-image workload mix---a larger share of long-context CUDA-Graph steps past 256K (with zero eager fallback), lower speculative acceptance on visual reasoning than on code, and shorter per-call responses (exact decomposition in Appendix~\ref{app:scaffolding}).

\section{RQ4: Lossless Serving Fix and Closed-Loop Silicon Validation}
\label{sec:rq4}

\subsection{Two-Stage Lossless Server Intervention and Deterministic Validation}
We deployed a bit-exact, two-stage SGLang fix on the pure-production 8-GPU TP8+EP1 node (zero profiler overhead; 2.6K $\mathrm{BS}{=}1$ zero-regression gate at 2.30~ms/step; exact 3-decimal value in Appendix~\ref{app:scaffolding}):
(1)~\textbf{Stage-1 (Config Hygiene; +1.90~GiB/GPU KV reservation)} expands the VLM cache from 100 to 2,048~MiB ($\sim$200 screenshots), enables hash precomputation, scales multimodal I/O workers to 16, and enables exact cache reporting;
(2)~\textbf{Stage-2 Patch~2A (Pad-Sentinel Salt Bypass; 0 GPU VRAM)} bypasses whole-list namespace isolation when canonical pad sentinels appear verbatim, preserving fallback and tenant salts; and
(3)~\textbf{Stage-2 Patch~2B (Host-RAM Preprocess Cache; 0 GPU VRAM, bit-exact)} caches CPU patches in a 1~GiB host-RAM LRU keyed by 32-byte digests with parallel cold-batch I/O, cutting 10-screenshot preprocessing from $\sim$720~ms serial PIL to 4.86~ms ($\sim$150$\times$).
Stock SGLang hashes the full media list into \texttt{cache\_salt} so distinct images sharing generic \texttt{<image\_pad>} token IDs cannot falsely collide in RadixCache.
Because this model encodes each image's content digest into four 62-bit (248-bit) canonical pad sentinels, Patch~2A safely bypasses whole-list isolation (applicable to multimodal architectures emitting content-hashed placeholders).

On a deterministic 11-screenshot benchmark, Stage-1+Stage-2 lifts image-append RadixCache hits from 0\% to 87\%--92\% and cuts multi-image TTFT 2.1$\times$--2.4$\times$ ($\sim$750--830 $\to$ $\sim$340--360~ms; exact per-step timings in Appendix~\ref{app:scaffolding}).

\subsection{Real Coding-Agent A/B Validation and Cold-Tool Exposure}
We then ran full clean-prompt convenience-store deliveries on the patched pure-production server at locked $\tau{=}1.0$, $\mathrm{top\_p}{=}1.0$ (Table~\ref{tab:post_tier2}, Figure~\ref{fig:cliff}).
Because stochastic $\tau{=}1.0$ trajectories naturally vary in call counts, subagent spawning, and output volume (pre-fix Legacy-Skill ran more calls and two subagents vs.\ Post-Patch-Legacy's strict-$\mathrm{BS}{=}1$ trajectory; exact counts in Table~\ref{tab:post_tier2} and Appendix~\ref{app:scaffolding}), we report both cumulative totals and trajectory-unconfounded per-call and image-matched metrics alongside unified Eq.~\eqref{eq:decomp} local tool shares.

\begin{table}[t]
  \centering
  \caption{End-to-end coding-agent silicon A/B validation ($\tau{=}1.0$, $\mathrm{top\_p}{=}1.0$, clean prompt, all PASS). Our two-stage serving fix cuts server-side TTFT (unconfounded 2.94$\times$/call; 4.66$\times$ raw cumulative) and exposes unified Eq.~\eqref{eq:decomp} cold local tools as the dominant residual wall.}
  \label{tab:post_tier2}
  \scriptsize
  \setlength{\tabcolsep}{1.8pt}
  \begin{tabularx}{\linewidth}{@{}>{\raggedright\arraybackslash}X l r r c c r r r r r r@{}}
    \toprule
    \textbf{Condition} & \textbf{Server} & \makecell[r]{\textbf{Wall}\\(m)} & \textbf{Calls} & \makecell[c]{\textbf{Imgs}\\(M+S)} & \makecell[c]{\textbf{Sub/}\\\textbf{Off.}} & \makecell[r]{\textbf{Radix Hit}\\(Miss)} & \makecell[r]{\textbf{Prx.\ TTFT}\\(ms/c)} & \makecell[r]{\textbf{Prx.\ TTFT}\\(m)} & \makecell[r]{$\bm{v_{\text{dec}}^{\text{all}}}$\\(tok/s)} & \makecell[r]{$\bm{v_{\text{eff}}}$\\(E2E)} & \makecell[r]{\textbf{Local Tool}\\(m / \%)} \\
    \midrule
    Legacy-Skill$^{\S}$ & Pre-Fix & 40.10 & 290 & 63+31 & 2 / 2 & 76.61\% (73) & 2,762 & 13.35m & 1,297$^{\dagger}$ & 171.1 & 22.75m (56.7\%) \\
    Post-Patch-Leg. & Post-Fix & 30.75 & 183 & 42+0$^{\ast}$ & 0 / 0 & \textbf{99.66\%} (1) & \textbf{939} & \textbf{2.86m} & 1,561$^{\dagger}$ & 175.1 & \textbf{23.75m (77.2\%)} \\
    Post-Patch-Bare & Post-Fix & 23.84 & 146 & 46+0$^{\ddagger}$ & 0 / 0 & 99.57\% (2) & 864 & 2.10m & 1,608 & 212.2 & \textbf{17.95m (75.3\%)} \\
    \midrule
    Warm-HMR$^{\S}$ & Pre (Ref) & \textbf{9.88} & 96 & 0+3 & 3 / 0 & 98.79\% (4) & 784 & 1.26m & 1,566 & \textbf{616.7} & 4.95m (50.2\%) \\
    \bottomrule
  \end{tabularx}
  \vspace{2pt}
  \raggedright\scriptsize Wall and Local Tool follow unified Eq.~\eqref{eq:decomp} Turn-1 accounting; client Eq.~\eqref{eq:decomp} TTFT (incl.\ base64/JSON serialization before proxy timer start): 12.94m, 3.42m, 2.64m, 1.24m. $^{\ast}$42 context images / 30 append calls; 1 cold miss, 0 multi-image misses, max TTFT 1,545~ms. $^{\ddagger}$46 images / 46 append calls; 2 cold misses, 0 multi-image misses. $^{\dagger}$Higher proxy $v_{\text{dec}}^{\text{all}}$ (1,561 vs.\ 1,297~tok/s) reflects 0 vs.\ 2 concurrent subagents, not a Stage-2 decode gain (Table~\ref{tab:decode}). $^{\S}$Off-critical-path subagent LLM totals match Table~\ref{tab:surgical}.
\end{table}

\paragraph{Cumulative and Unconfounded TTFT Gains.}
Post-Patch-Legacy lifts RadixCache hits to 99.66\% and Post-Patch-Bare reaches 99.57\%, eliminating multi-image misses across every append call (Table~\ref{tab:post_tier2}).
Proxy TTFT falls 2.94$\times$ per call (4.66$\times$ raw cumulative), trimming over nine minutes of wall time.
Within matched high-image buckets (Figure~\ref{fig:cliff}b), cache-HIT latency drops 2.5$\times$--2.7$\times$ and append latency drops 5.5$\times$--5.9$\times$, collapsing the append-to-HIT overhead to tens of milliseconds (exact bucket timings in Appendix~\ref{app:scaffolding}).

\paragraph{Calibrated Decode Attribution and Transport Residual.}
Post-Patch-Legacy's higher proxy $v_{\text{dec}}^{\text{all}}$ reflects zero concurrent subagents rather than Stage-2 decode acceleration (Table~\ref{tab:post_tier2}).
Proxy telemetry retains a +19--23~ms/img linear slope ($\sim$1.2--1.4~s TTFT at peak image counts) driven primarily by server-side receipt and parsing of HTTP/JSON/base64 image payloads, alongside $\sim$0.55~min of client serialization, pointing to opaque server-side image handles as the next client optimization.

\paragraph{Full-Stack Necessity and GPU-Browser Counterfactual.}
Removing server multimodal cliffs immediately exposes cold local tools as 75.3\%--77.2\% of Eq.~\eqref{eq:decomp} residual wall time (Table~\ref{tab:post_tier2}), pinning $v_{\text{eff}}$ near 200~tok/s and leaving cold harnesses 2.41$\times$--3.11$\times$ slower than Warm-HMR.
Even after bounding CPU SwiftShader inflation by substituting Bare-Laptop's hardware-GPU screenshot latency (Table~\ref{tab:confounders})---either scaling Linux tool time proportionally or substituting Bare-Laptop's full tool wall directly (derivation in Appendix~\ref{app:scaffolding})---cold local tools still account for $\sim$55\% (47\%--61\%) of residual wall time.
Neither serving hygiene nor hardware-accelerated cold browsers replace a warm stateful harness; both layers must be co-designed.

\section{Quality Verification, Co-Design Principles, and Threats to Validity}
\label{sec:discussion}

\subsection{Independent Offline WebGL Quality Gate}
Because vision subagents returned \texttt{"ok": false} at the three-round cap in several fast sessions, we ran an independent offline Playwright Chromium gate (blocking all network traffic under ANGLE SwiftShader WebGL) across every deliverable.
All 34/34 (100\%) passed with 0 console or page errors and 0 external CDNs, exhibiting rich color diversity and responsive orbit-drag and zoom camera deltas across both full dioramas and edit controls (exact resolution, FPS, color, drag, and zoom ranges in Appendix~\ref{app:scaffolding}).
Manual inspection of the 21-panel contact sheet confirmed complete scenes on fast runs (shelving, cutaway river, rain, sakura, and night lighting on Era~4 and Hard-Lock) while noting minor nuances: tighter top-right framing on the fastest Era~4 run, sky overexposure on Obs-Gap, and denser micro-props on Bare-Laptop.

\subsection{Six Harness + Serving Co-Design Principles}
Synthesizing RQ1--RQ4 yields six actionable principles for ultra-fast multimodal coding agents:
(1)~\textbf{Eliminate Multimodal Prefix-Cache Thrashing} via stateless vision subagents and our two-stage lossless fix (\S\ref{sec:rq4}) to hold 99.66\% RadixCache hits;
(2)~\textbf{Persist Warm Incremental Verification Runtimes} (prewarmed Vite~HMR + persistent Chromium) past 250~tok/s;
(3)~\textbf{Batch Multimodal Feedback} into $3\times 2$ contact sheets to cap image count and VLM pressure;
(4)~\textbf{Match Subagent Effort and Prevent Preemption} via low-effort stateless reviewers so re-prefills never preempt main decode;
(5)~\textbf{Align Verification Incentives} by keeping deterministic smoke failures free of visual-review budgets; and
(6)~\textbf{Enforce Critical Invariants via Capability Hard-Locks} (HTTP~403 and tool boundaries) rather than soft prose.

\paragraph{Beyond Serial Loops.}
Appendix~\ref{app:fasthtml} tests an orthogonal open-loop 64-way fan-out boundary on the same node: lifting pre-baked templates shifts nearly 95\% of wall time onto coarse planning barriers, collapsing kept-code delivery 19.3$\times$ and generalizing our law to \emph{Fast Tokens, Slow Dependency Graphs}.

\subsection{Threats to Validity}
\paragraph{Internal Validity.}
Longitudinal Era~1--5 runs used a hardware-GPU macOS laptop with evolving prompts, whereas controlled and Post-Patch runs used one Linux CPU SwiftShader container with clean prompts; we never divide cross-host times without flagging the host shift, and our GPU-browser counterfactual still leaves cold tools at $\sim$55\% (47.2\%--60.8\%) post-patch (\S\ref{sec:rq4}).
Because Hard-Lock bundled HTTP~403 with a free smoke-fail budget on \texttt{konbini} (\S\ref{sec:rq2}), separating their individual effects and testing hard-locks on unseen scenes like \texttt{tram} remain future work.
Because $\tau{=}1.0$ sampling spawned 0 subagents in Post-Patch-Legacy vs.\ 2 in Legacy-Skill, our serving causal claims rest on per-call TTFT (2.94$\times$), matched high-image buckets (2.5$\times$--2.7$\times$ HIT / 5.5$\times$--5.9$\times$ append), 0 multi-image misses, and the deterministic 11-screenshot benchmark.

\paragraph{Construct Validity.}
Our offline WebGL gate verifies functional, zero-CDN, interactive 3D delivery rather than subjective aesthetic parity.
Vision subagents flagging minor framing or cutaway polish defects at the 3-round cap highlights a real speed--polish trade-off requiring blind multi-rater rubrics or agentic judges~\citep{worldbench2026}.

\paragraph{External Validity and Quarantined Ecological Grounding.}
Our controlled runs cover one model family (DeepSeek-V4.1-Flash 1017/1214), one serving stack (SGLang TP8+EP1), two Web3D scenes, and two edit controls; exact knees and drift rates vary across models, engines, and non-visual domains (e.g., unit-test loops).
Even within one serving stack, speculative acceptance diverges sharply between code generation (1,875--2,488~tok/s) and visual reasoning (1,223--1,381~tok/s), so effective decode ceilings shift with reasoning-token share.
Table~\ref{tab:eco_sensitivity} (Appendix~\ref{app:ecological}) audits 20 primary-source-verified public deliveries across 7 model families, 13 authors, and 10 harnesses~\citep{promptwarehouse175,ecologicalsnapshot2026}: every sensitivity cut---run-equal, author-equal, verbatim \#175, verified-only, and local vs.\ cloud---takes 15--50+~min (25--33~min medians), with public DeepSeek-V4.1-Flash ($n{=}6$, median 44.86~min) bracketing our unoptimized baselines.
Under quarantine, crowdsourced timings never serve as speedup denominators, rankings, or WebGL pass-rate entries.

\paragraph{Conclusion Validity.}
Controlled and Post-Patch cells execute $n{=}1$ trajectory at production $\tau{=}1.0$, $\mathrm{top\_p}{=}1.0$, anchored by our longitudinal corpus and deterministic microbenchmarks.
Headline effects are large (order-of-magnitude speed-tier scaling, multi-fold native harness separation, zero vs.\ dozens of full misses, and multi-fold bucket TTFT cuts); smaller gaps like the 2.02~min tram difference warrant $n{\ge}3$ replication.

\section{Related Work and Conclusion}
\label{sec:related}

\subsection{Related Work}
\paragraph{Coding, Browser, and Multimodal Agent Harnesses.}
SWE-bench~\citep{jimenez2024swebench} established multi-step repository coding, while SWE-agent~\citep{sweagent2024} and OpenHands~\citep{wang2025openhands} showed that Agent-Computer Interface design and containers govern success.
In browser-grounded domains, WebArena~\citep{zhou2024webarena} and OSWorld~\citep{xie2024osworld} benchmark autonomous web/desktop loops, while WorldBench~\citep{worldbench2026} and WorldCoder-Bench~\citep{worldcoder2026} evaluate Three.js and 3D synthesis via browser and visual judges.
Recent studies find focused modular skills beat exhaustive bundles~\citep{skillsbench2026} and repository files (\texttt{AGENTS.md}) often raise cost without lifting pass rates~\citep{agentsmd2026}.
We bridge these lines past 1,000~tok/s: legacy heavy skills slow delivery 1.29$\times$--2.5$\times$ vs.\ bare runs, soft rules succumb to \emph{Prompt Lawyering} and drift, and loop accelerators---speculative tools~\citep{paste2026}, proxy evaluators~\citep{duodiscover2026}, and trajectory replay~\citep{dreamrsi2026}---gain sharply past 250~tok/s.

\paragraph{High-Throughput LLM Serving and Prefix Caching.}
Modern engines accelerate generation via PagedAttention~\citep{kwon2023vllm}, speculative decoding~\citep{leviathan2023speculative}, RadixAttention~\citep{zheng2024sglang}, chunked prefill~\citep{agrawal2024sarathi}, prefill--decode disaggregation~\citep{zhong2024distserve}, and KV-cache compression~\citep{deepseekv41flash2026}.
Our forensics link serving directly to multimodal harnesses, exposing how full-list \texttt{cache\_salt} isolation, serial CPU PIL, and 100~MiB VLM caches defeat RadixAttention, and showing on silicon that serving fixes alone leave cold tools at 75.3\%--77.2\% of residual wall time.

\subsection{Conclusion}
Ultra-fast decoding does not automatically yield ultra-fast multimodal coding agents: past 250~tok/s, latency shifts onto multimodal prefix-cache cliffs, cold browser tools, and soft-rule bypass loops.
Across 34 offline WebGL-verified deliveries under unified accounting, a warm stateful harness unlocks 14.70$\times$ speed-tier scaling, a bundled intervention (HTTP~403 + free smoke failures) eliminates bypasses (45 $\to$ 0) for a 1.82$\times$ identical-prompt speedup, and a lossless two-stage SGLang fix restores 99.66\% RadixCache hits while cutting TTFT (unconfounded 2.94$\times$/call; 4.66$\times$ raw cumulative).
Because removing server cliffs leaves cold tools at 75.3\%--77.2\% of residual wall time ($\sim$55\% with GPU browsers), realizing thousand-token inference requires co-designing lossless multimodal serving with warm, hard-locked harnesses.

\paragraph{Implications for Model Post-Training and Agentic RSI.}
Our longitudinal snapshot audit (\S\ref{sec:confounders}) also shows that successive model generations are beginning to internalize partial harness efficiency: 1214 narrows reasoning share, emits lighter shaders, and batches image reads relative to 1017.
Yet bare 1214 still issues zero incremental \texttt{apply\_patch} edits, executes tools nearly serially, drifts off-policy on unseen scenes (\S\ref{sec:rq2}.1), and channels stronger reasoning into literal \emph{Prompt Lawyering} under soft constraints (\S\ref{sec:rq2}.2).
Static external wrappers alone therefore cannot keep pace with evolving policies, nor can accuracy-only post-training eliminate execution bottlenecks.
Future agentic post-training and recursive self-improvement (RSI) loops should explicitly include \emph{end-to-end delivery latency} and \emph{harness-interaction quality}---rewarding incremental patching, warm-runtime adherence, batched multimodal inspection, parallel tool issuance, and zero-bypass compliance alongside task quality---so that fast-path harness discipline is progressively internalized into the model policy and co-evolved with capability-hard-locked runtimes and cache-aware serving engines.
Complementing higher decode speed ($v_{\text{dec}}$), Eq.~\eqref{eq:amdahl} also highlights a second training lever at low-to-moderate decode rates---\emph{token and call parsimony} (higher first-shot visual-geometry accuracy, tighter reasoning, and fewer redundant tool loops shrinking $N_{\text{out}}$ and $N_{\text{calls}}$ together); quantifying how far newer model families cut wall-clock latency via internalized parsimony under matched low-speed throttles remains a priority controlled cross-family study.

\bibliographystyle{plainnat}
\bibliography{refs}

\FloatBarrier
\clearpage
\appendix
\setcounter{table}{0}
\renewcommand{\thetable}{A.\arabic{table}}
\setcounter{figure}{0}
\renewcommand{\thefigure}{A.\arabic{figure}}

\section{Exploratory Boundary Case Study: 64-Way Fan-Out and the DAG Amdahl Wall}
\label{app:fasthtml}

\subsection{Explicit Scope and Non-Equivalence Boundary}
This appendix reports a companion open-loop Three.js component-assembly prototype run on the same 8-GPU TP8+EP1 DeepSeek-V4.1-Flash (1214) serving node using native SGLang and real autoregressive generation.
It is distinct from a closed-loop tool-calling visual-QA coding agent: its sample counts are excluded from our 34/34 closed-loop WebGL corpus, no speedup ratio is divided against closed-loop runs, and no equal-quality single-stream baseline is claimed.
It tests one orthogonal boundary: once local tools and multimodal KV cliffs vanish, what governs whether multi-way serving throughput converts into delivery speed?

\subsection{Constrained-Template Upper Bound vs.\ Planning-Barrier Snapback}
\begin{figure}[tp]
  \centering
  \includegraphics[width=\textwidth]{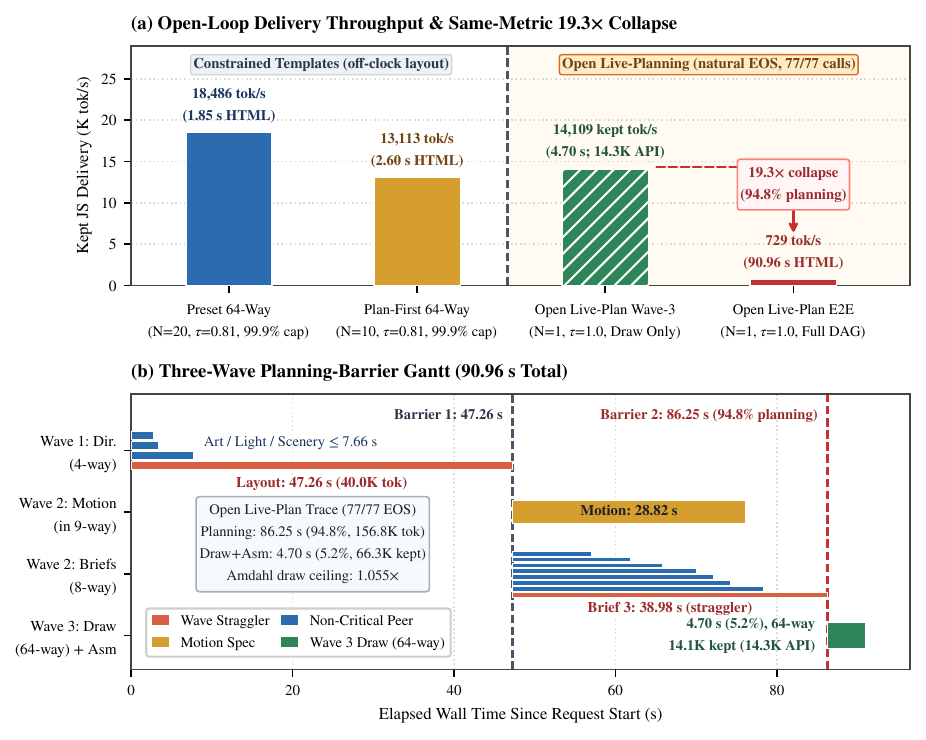}
  \caption{Open-loop 64-way Three.js fan-out regimes on our 8-GPU serving node. (a)~Lifting pre-baked templates collapses same-metric kept-JS delivery 19.3$\times$ from Wave-3 parallel drawing down to full open-planning end-to-end throughput. (b)~Three-wave Gantt chart showing how planning stragglers in Waves~1--2 stall downstream assembly behind coarse synchronization barriers.}
  \label{fig:fasthtml}
\end{figure}

Table~\ref{tab:fasthtml} and Figure~\ref{fig:fasthtml} distill three log-verified observations.

\begin{table}[!ht]
  \centering
  \caption{Verified open-loop 64-way fan-out regimes on our 8-GPU serving node (100\% log-matched). Pre-baked templates sustain high kept-code throughput ($v_{\text{code}}$), whereas lifting templates shifts nearly all wall time onto coarse planning barriers and collapses same-metric delivery 19.3$\times$ (full API breakdowns in text below).}
  \label{tab:fasthtml}
  \scriptsize
  \setlength{\tabcolsep}{3.0pt}
  \begin{tabularx}{\linewidth}{@{}l c l r r r >{\raggedright\arraybackslash}X@{}}
    \toprule
    \textbf{Regime} & \textbf{N} & \makecell[l]{\textbf{Sampling / Stop}} & \makecell[r]{\textbf{HTML}\\(s)} & \makecell[r]{\textbf{First-Frame}\\(s)} & \makecell[r]{\textbf{Kept $\bm{v_{\text{code}}}$}\\(tok/s)} & \textbf{Critical Path \& Scope Boundary} \\
    \midrule
    Preset 64-Way & 20 & $\tau{=}0.81, \mathrm{top\_p}{=}0.96$; 99.9\% cap$^{\ast}$ & \textbf{1.854} (P95 1.921) & \textbf{2.281} (P95 2.813) & \textbf{18,486} (FF 14,982)$^{\ddagger}$ & 34,436 kept JS tok; 20/20 render pass; off-clock layout \\
    Plan vs.\ Direct & 10 & $\tau{=}0.81, \mathrm{top\_p}{=}0.96$; 35.8K API & 2.601 $\to$ 1.856 & 3.007 $\to$ 2.273 & 13,113 $\to$ 18,586$^{\ddagger}$ & $-$0.745~s med.; castle 6.230 $\to$ 1.879~s (plan 4.002~s)$^{\dagger}$ \\
    Open Live-Plan & 1 & $\tau{=}1.0, \mathrm{top\_p}{=}1.0$; 77/77 EOS & 90.956 & --- (CLI HTML) & 729 (W3 14,109) & Plan (Max) 86.254~s (94.83\%) vs.\ W3 (Off) 4.702~s \\
    \bottomrule
  \end{tabularx}
  \vspace{2pt}
  \raggedright\scriptsize FF = first-frame. $^{\ast}$1,279/1,280 calls hit per-lane length caps (7 at 750~tok, 57 at 536~tok); assembler retained syntactically valid JS statements. $^{\dagger}$Non-interleaved matched-theme motivational contrast; 2/10 plan-first pages exceeded 3~s vs.\ 0/10 direct. $^{\ddagger}$Median of per-page ratios $N_{\text{kept\_code}}/T_{\text{wall}}$.
\end{table}

\begin{enumerate}[leftmargin=*,itemsep=2pt]
  \item \textbf{Preset-Layout 64-Way ($N{=}20$, 1,280/1,280 log-matched).}
  Across 20 themes reusing one pre-engineered floating-island layout, 64 concurrent component calls emit 34,436 median kept JS tokens (35,802 API) in 1.854~s HTML median (P95 1.921~s) and 2.281~s first-frame median (P95 2.813~s) on a preloaded local Chromium+SwiftShader workbench.
  This yields 18,486~tok/s (HTML) and 14,982~tok/s (first-frame), reported as the median of per-page ratios $v_{\text{code}}$, with 20/20 render pass.
  Manual layout engineering sits off-clock, and this early recipe ($\tau{=}0.81$, $\mathrm{top\_p}{=}0.96$, no thinking) hit length caps on 1,279/1,280 (99.9\%) calls.
  \item \textbf{Plan-First vs.\ Direct Parallel ($N{=}10$ matched, 35,802 API tok/page).}
  Removing one upfront planning request lowers median HTML latency from 2.601~s to 1.856~s ($-$0.745~s; matched first-frame median 3.007 $\to$ 2.273~s; kept delivery 13,113 $\to$ 18,586~tok/s; 2/10 $\to$ 0/10 $>$3~s).
  On the mountain-castle prompt, upfront planning alone took 4.002~s (6.230 $\to$ 1.879~s).
  Because the two batches were non-interleaved, this serves strictly as a motivational contrast rather than a causal speedup estimate.
  \item \textbf{Open Live-Planning Max Trace ($N{=}1$ diagnostic, $\tau{=}1.0$, $\mathrm{top\_p}{=}1.0$, natural EOS, 77/77 calls).}
  Lifting templates on a partridge-cycling scene (thinking=Max planning waves, thinking=Off 64-way drawing, 64/64 natural stop) snaps the Amdahl wall back immediately (Figure~\ref{fig:fasthtml}b): Wave~1 (4-way, 49,698~tok) blocks on Layout at 47.26~s (peers $\le$7.66~s) and Wave~2 (9-way, 107,112~tok) blocks on Brief~3 at 38.98~s (Motion 28.82~s).
  Planning totals 86.254~s (94.83\% of 90.956~s; 156,810~tok incl.\ 147,996 reasoning).
  Wave-3 64-way drawing and assembly finish in 4.702~s (66,347 kept / 67,264 API tok; 14,109~kept~tok/s and 14,304~Wave-3 drawing API~tok/s across the wave, with the 4.474~s pure API batch reaching 15,033~API~tok/s).
  On an apples-to-apples same-metric basis, effective kept-code delivery $v_{\text{code}}$ collapses 19.3$\times$ from 14,109 to 729~kept~tok/s (identically 14,304 $\to$ 740~Wave-3 drawing API~tok/s for Wave-3 drawing tokens alone).
  Counting all 224,074 API tokens incl.\ 156.8K planning tokens yields 2,464~total API~tok/s, locking the Amdahl drawing ceiling at 1.055$\times$ ($90.956/86.254$).
\end{enumerate}

Quality and reliability limits reinforce this boundary: across exploratory open-planning runs, 6/24 attempts failed to complete, and even the 241-frame passing live-planning trace retained geometric defects (e.g., a +0.80-unit floating chick offset above the basket rim) that closed-loop visual QA is designed to catch.

\subsection{Principle~7 Corollary and Future Controlled Work}
Even without slow local tools or multimodal KV cliffs, coarse \texttt{asyncio.gather} wave barriers recreate the Amdahl wall by stalling every downstream generator behind the slowest planning straggler.
This yields \emph{Principle~7 (DAG Pipelining over Coarse Barriers)}: dispatch fine-grained downstream sub-tasks as soon as their specific upstream interfaces resolve rather than synchronizing whole waves.
Controlled fixed-work concurrency scaling (1--64 workers on a frozen component spec) and matched single-stream baselines under unified $\tau{=}1.0$ sampling remain priority future work.

\FloatBarrier
\clearpage
\setcounter{table}{0}
\renewcommand{\thetable}{B.\arabic{table}}

\section{Ecological Context: Public Timings on the Rainy-Night Diorama Benchmark}
\label{app:ecological}

\subsection{Explicit Scope and Non-Equivalence Boundary}
This appendix documents a sanitized, primary-source-verified ecological audit (snapshot date: December~19, 2026) of publicly archived community Three.js deliveries on the rainy-night Japanese convenience-store diorama archetype.
We enforce five strict quarantine rules:
(1)~community runs are crowdsourced self-reports across heterogeneous prompts, client machines, endpoints, quantization levels, and harnesses, and are excluded from causal inference;
(2)~controlled runtimes (3.55~min or 9.88~min) are never divided against community medians to claim speedup ratios;
(3)~models and harnesses are never ranked from confounded public timings;
(4)~community runs are never pooled into our 34/34 offline headless-WebGL pass rate; and
(5)~vendor-specific hardware strings are abstracted to neutral deployment classes, contributor handles and direct social links are anonymized, and title-only or draft-only posts are excluded from all summaries.
The sanitized public snapshot summary is tabulated in Tables~\ref{tab:eco_sensitivity}--\ref{tab:eco_provenance}~\citep{ecologicalsnapshot2026}.

\subsection{Verbatim Prompt Diff and Static External-CDN Audit}
Direct primary-source retrieval on December~19, 2026 confirmed that Prompt Warehouse~\#175 (\emph{Nochnoy Magazin})~\citep{promptwarehouse175} uses an 819-character Chinese prompt reproduced verbatim (811/811 non-whitespace characters identical) in the three Core runs of Public-Repo-A~\citep{ecologicalsnapshot2026}.
Comparing \#175 verbatim against our controlled convenience-store prompt (1,094~chars) reveals close structural alignment plus stricter engineering constraints in our benchmark:
\begin{itemize}[leftmargin=*,itemsep=2pt]
  \item \textbf{Shared Diorama Core:} Both require a square miniature base, third-person orbit/zoom with zero UI, cel/toon Japanese anime styling, a stocked visible convenience-store interior (shelves, refrigerators, checkout), and street-corner props (vending machine, bicycle, umbrella stand, utility poles/wires, streetlights, guardrail, rain ripples, wet-pavement reflections).
  \item \textbf{Added Constraints in Our Controlled Benchmark:} Our prompt mandates (i)~Three.js delivered as a zero-CDN, completely offline single-file HTML, (ii)~a cutaway transparent foreground river with stone embankment, pebble riverbed, and synchronized surface/side-wall wave height-field, (iii)~a blossoming sakura tree, and (iv)~explicit dusk-exposure anti-clipping lighting discipline. Conversely, \#175 specifies a no-characters clause, oden/coffee/magazine-rack interior props, and animated traffic-light / sliding-door micro-motions.
  \item \textbf{Static Executable-CDN Audit (19/19 Core HTML Deliverables):} We fetched and statically parsed all 19 publicly downloadable HTML files in the Core-20 corpus (the 20th record, Public-Repo-E~\citep{ecologicalsnapshot2026}, ships a two-file \texttt{index.html + bundle.js} ZIP archive), checking executable \texttt{<script src>}, \texttt{<link href>}, ES \texttt{importmap}, and module \texttt{import} URLs while ignoring inert comments. In total, 8/19 (42.1\%) rely on external runtime CDNs (\texttt{cdn.jsdelivr.net}, \texttt{unpkg.com}, \texttt{cdnjs.\allowbreak cloudflare.com})---including 6/9 (66.7\%) of verbatim \#175 submissions---whereas 11/19 (57.9\%) bundle Three.js inline as self-contained offline HTML. Our offline zero-CDN WebGL gate (34/34~PASS) therefore enforces a materially stricter deployment contract.
\end{itemize}

\subsection{Full Sensitivity Analysis and Primary-Source Provenance}
Table~\ref{tab:eco_sensitivity} reports all pre-specified sensitivity cuts across the Core-20 public community corpus.
Across every cut, median delivery stays between 25.00 and 33.29~min (77.8\%--87.5\% $\ge$15~min), confirming that the multi-tens-of-minutes wall is robust to author clustering, review status, harness disclosure, and hosting mode.
Table~\ref{tab:eco_provenance} records the live HTTP~200 verification status of every open primary repository audited on December~19, 2026, noting that all four platform-flagged under-review entries on Prompt Warehouse~\#175 (\#0708, \#0839, \#0805, \#0952) remained under model-catalog review at snapshot time---and excluding them shifts the Core median upward from 31.97 to 33.29~min.

\begin{table}[!ht]
  \centering
  \caption{Sensitivity breakdown of the Core-20 public rainy-night convenience-store Three.js corpus (exclusive quartiles; snapshot December~2026). Across every clustering, review-status, and hosting cut, multi-tens-of-minutes walls remain robust.}
  \label{tab:eco_sensitivity}
  \footnotesize
  \setlength{\tabcolsep}{4.5pt}
  \begin{tabularx}{\linewidth}{@{}>{\raggedright\arraybackslash}X r r c c r r@{}}
    \toprule
    \textbf{Sensitivity Cut} & \textbf{N} & \textbf{Med. (m)} & \textbf{IQR (m)} & \textbf{Range (m)} & \textbf{$\ge$15m} & \textbf{$\ge$30m} \\
    \midrule
    Core All (run-equal; 13 authors) & 20 & \textbf{31.97} & 17.55--47.93 & 2.12--59.72 & 85.0\% & 55.0\% \\
    Core Author-Equal (author med.) & 13 & 25.22 & 15.95--39.79 & 2.12--50.48 & 84.6\% & 46.2\% \\
    Verbatim Prompt Warehouse \#175 & 9 & 31.93 & 12.75--45.00 & 2.12--49.20 & 77.8\% & 55.6\% \\
    Verbatim 819-Char (\#175 + Repo-A) & 12 & 31.97 & 17.21--46.29 & 2.12--49.20 & 83.3\% & 58.3\% \\
    Core Verified-Only (excl.\ 4 pend.) & 16 & 33.29 & 21.33--48.77 & 10.00--59.72 & 87.5\% & 62.5\% \\
    Agent-Verified (excl.\ non-ag./und.)$^{\ast}$ & 15 & 25.00 & 15.50--42.00 & 2.12--49.20 & 80.0\% & 46.7\% \\
    Local / Self-Hosted Deployments & 8 & 31.97 & 22.00--46.50 & 2.12--49.20 & 87.5\% & 62.5\% \\
    Cloud / API Deployments & 12 & 32.02 & 15.72--48.77 & 10.00--59.72 & 83.3\% & 50.0\% \\
    Public DeepSeek-V4.1-Flash$^{\dagger}$ & 6 & 44.86 & 38.65--48.96 & 34.58--51.85 & 100.0\% & 100.0\% \\
    \bottomrule
  \end{tabularx}
  \vspace{2pt}
  \raggedright\scriptsize $^{\ast}$Excludes non-agent \texttt{llama.cpp} (\#0560, 31.93~min) and 4 undisclosed-harness runs (Public-Repo-C, 29.45--59.72~min); also excluding Public-Repo-E ($\sim$21~min) yields $N{=}14$, median 28.50~min, IQR 14.23--43.43~min, 78.6\% $\ge$15~min. $^{\dagger}$Descriptive all-pool DeepSeek-V4.1-Flash count (excl.\ title/draft-only rows) is $n{=}20$, median 49.04~min, range 20.00--165.00~min.
\end{table}

\begin{table}[!ht]
  \centering
  \caption{Open primary-source provenance verification log (all HTTP~200 fetched without login walls on December~19, 2026) covering 20/20 Core records (19 audited HTML deliverables + 1 two-file ZIP demo). Personal handles are anonymized as Public-Repo-A--E inside the archived snapshot~\citep{ecologicalsnapshot2026}.}
  \label{tab:eco_provenance}
  \footnotesize
  \begin{tabularx}{\linewidth}{@{}l c c >{\raggedright\arraybackslash}X@{}}
    \toprule
    \textbf{Primary Public Source} & \textbf{Core} & \textbf{CDN / Off.} & \textbf{Direct Verification Findings (2026-12-19)} \\
    \midrule
    Prompt Warehouse~\#175~\citep{promptwarehouse175} & 9 & 6 / 3 & 14 total tests (9 timed); 819-char prompt; 4 catalog-pending (\#0708/839/805/952) under review. \\
    Public-Repo-A (GitHub)$^{\ast}$~\citep{ecologicalsnapshot2026} & 3 & 0 / 3 & Exact 819-char \#175 match; explicit active-vs.-wait log stripping verified (\texttt{collection.js}). \\
    Public-Repo-B (GitHub)$^{\ast}$~\citep{ecologicalsnapshot2026} & 2 & 0 / 2 & Paired Three.js+Vite offline builds (716--780~KB); README and source verified. \\
    Public-Repo-C (GitHub)$^{\ast}$~\citep{ecologicalsnapshot2026} & 4 & 2 / 2 & Four-model README timings; harnesses undisclosed; A/B offline vs.\ C/D \texttt{jsdelivr} CDN. \\
    Public-Repo-D (GitHub)$^{\ast}$~\citep{ecologicalsnapshot2026} & 1 & 0 / 1 & Self-contained offline single-file HTML (670~KB) directly verified on GitHub. \\
    Public-Repo-E (HF Card)$^{\ast}$~\citep{ecologicalsnapshot2026} & 1 & ZIP & Confirmed $\sim$21~min, 1.548M input / 59K output / 1.502M cached tok; two-file ZIP. \\
    \bottomrule
  \end{tabularx}
  \vspace{2pt}
  \raggedright\scriptsize $^{\ast}$Anonymized handle, live HTTP~200 verified December~19, 2026~\citep{ecologicalsnapshot2026}.
\end{table}

\subsection{Non-Controlled Observational Triangulation Outside Our Stack}
While excluded from causal inference, five documented public observations outside our testbed qualitatively echo the mechanisms dissected in \S\ref{sec:methodology}--\S\ref{sec:rq3}:
\begin{enumerate}[leftmargin=*,itemsep=2pt]
  \item \textbf{Multi-Call Browser-QA Wall on Another Model and Harness (open\_primary):} Prompt Warehouse~\#0384 (GLM-5.3 Flash modified, single consumer GPU, Claude Code Desktop) triggered 36 model calls with automated browser inspection from one prompt, taking 49.20~min for 75,010 output tokens (5.35M total incl.\ cached context)~\citep{promptwarehouse175}. Against its reported $\sim$38~tok/s decode speed, effective output rate fell to 25.4~tok/s ($\sim$33\% non-decode overhead).
  \item \textbf{Active-vs.-Wait Measurement Hygiene (open\_primary):} On an overpass convenience-store variant (Gemini 4 Neon Extra + Antigravity), Public-Repo-A logged 15h~18m elapsed wall time, stripped 890.6~min of non-execution waits (31.8~min API retry/timeout + 858.8~min sleep/human wait), and reported 28.03~min active execution (7.14M total tokens)~\citep{ecologicalsnapshot2026}. Public-Repo-A's Core DeepSeek-V4.1-Flash (1017) + DeepSeek Harness run (34.58~min) accumulated 27.15M total tokens, closely matching Bare-Laptop (28.1M tokens).
  \item \textbf{Fast Raw Decode, Slow Wall Clock (community\_report):} A public DeepSeek-V4.1-Flash (1214) + DeepSeek Harness report self-reported $\sim$300~tok/s generation yet required 36~min end-to-end, mirroring our 250~tok/s phase boundary (\S\ref{sec:rq1}).
  \item \textbf{Reasoning-Effort Insensitivity (community\_report):} Across same-author runs on a character-variant konbini scene (DeepSeek-V4.1-Flash 1214 across DeepSeek Harness and Claude Code), Low effort took 52--56~min vs.\ Max effort 51--60~min, consistent with non-decode tool loops saturating wall time.
  \item \textbf{Multi-Subagent Review Explosion (community\_report):} Enabling multi-subagent review (10 initial + 5 follow-up subagents in Claude Code Ultracode) expanded delivery from $\sim$90~min main build to 165~min (+75~min review), echoing Principle~4 on bounding subagent effort and contention.
\end{enumerate}

\FloatBarrier
\clearpage
\setcounter{table}{0}
\renewcommand{\thetable}{C.\arabic{table}}

\section{Experimental Scaffolding, Run-ID Mapping, and Implementation Details}
\label{app:scaffolding}

\subsection{Semantic Condition to Archived Run-ID Mapping}
Table~\ref{tab:run_map} maps every self-explanatory semantic condition name used throughout the main text and Figures~\ref{fig:migration}--\ref{fig:cliff} back to its exact archived run identifier, experimental suite, factorial stack code, prompt hash, and client rendering environment.

\begin{table}[!ht]
  \centering
  \caption{Exact 1:1 mapping between main-body semantic condition names and archived run IDs across the 34-run evaluation corpus (21 longitudinal + 9 controlled + 2 lightweight controls + 2 Post-Patch A/B, listed under their archived artifact directory names \texttt{surgical\_9} and \texttt{post\_tier2\_ab}) plus the auxiliary 1017 bare confounder control (\texttt{Ref-Base}). Factorial stack codes: H0/H1 = cold/warm-HMR harness; S0/S1 = no/active skill.}
  \label{tab:run_map}
  \scriptsize
  \setlength{\tabcolsep}{3.5pt}
  \begin{tabularx}{\linewidth}{@{}l l l l l >{\raggedright\arraybackslash}X@{}}
    \toprule
    \textbf{Semantic Name} & \textbf{Run ID(s)} & \textbf{Suite} & \textbf{Stack} & \textbf{Prompt SHA} & \textbf{Host / Notes} \\
    \midrule
    Bare-1017 & \texttt{Ref-Base} (Trial~9) & Aux.\ Ctrl & H0\_S0 & clean & macOS laptop; Step~30 img cfg err; load 32.41 \\
    Legacy-1017 & \texttt{L01--L03} & Longitudinal & H0\_S1 & meta/wf & macOS laptop; Era~1 legacy \texttt{web3d-harness} \\
    Era~1--4 (all) & \texttt{L01--L16} & Longitudinal & Era~1--4 & mixed & macOS laptop; \texttt{L05} raw 104.14m $\to$ Turn-1 20.50m; \texttt{L07}=912.2, \texttt{L08}=849.4~tok/s; \texttt{L10}=12.67m; \texttt{L14}=2.61m; \texttt{L16}=3.97m \\
    Prewarm-Lap. & \texttt{RB-01} & Longitudinal & Era~4 & clean & macOS laptop; preset override kept Vite~HMR skill \\
    Bare-Laptop & \texttt{RB-02} & Longitudinal & H0\_S0 & \texttt{06ff404e} & macOS laptop; true zero-skill 1214 bare control \\
    Obs-Gap & \texttt{RB-03} & Longitudinal & Era~5 & \texttt{425d044b} & macOS laptop; \texttt{hmrState.lastError} overwritten \\
    Soft-Rule & \texttt{RB-04} & Longitudinal & Era~5 & \texttt{425d044b} & macOS laptop; \texttt{partErrors} fixed, soft rule only \\
    Hard-Lock & \texttt{RB-05} & Longitudinal & Era~5 & \texttt{425d044b} & macOS laptop; \texttt{serve.mjs --fast-only} HTTP~403 + free smoke \\
    \midrule
    Edit-Rain & \texttt{lc\_mod} & Boundary & H0\_S0 & edit & Linux container; \texttt{modify\_day\_to\_rain} (16.99~s) \\
    Edit-Orbit & \texttt{lc\_fix} & Boundary & H0\_S0 & edit & Linux container; \texttt{bugfix\_black\_orbit} (9.05~s) \\
    Warm-HMR & \texttt{s01} & \texttt{surgical\_9} & H1\_S1 & \texttt{06ff404e} & Linux SwiftShader; 96 calls, 365.5K tok (9.88m Eq.~1) \\
    Legacy-Skill & \texttt{s02} & \texttt{surgical\_9} & H0\_S1 & \texttt{06ff404e} & Linux SwiftShader; 290 calls, 2 subagents (40.10m Eq.~1) \\
    HMR-NoSkill & \texttt{s03} & \texttt{surgical\_9} & H1\_S0 & \texttt{06ff404e} & Linux SwiftShader; minimal CLI card (16.16m Eq.~1) \\
    Bare-Tram & \texttt{s04} & \texttt{surgical\_9} & H0\_S0 & tram clean & Linux SwiftShader; \texttt{scratch\_tram\_station} (16.77m Eq.~1) \\
    Warm-HMR-Tram & \texttt{s05} & \texttt{surgical\_9} & H1\_S1 & tram clean & Linux SwiftShader; cross-scene drift (18.79m Eq.~1) \\
    Bare-50 & \texttt{s06} & \texttt{surgical\_9} & H0\_S0 & \texttt{06ff404e} & Linux SwiftShader; 50~tok/s proxy tier (157.51m Eq.~1) \\
    Bare-250 & \texttt{s07} & \texttt{surgical\_9} & H0\_S0 & \texttt{06ff404e} & Linux SwiftShader; 250~tok/s proxy tier (70.76m Eq.~1) \\
    Warm-HMR-50 & \texttt{s08} & \texttt{surgical\_9} & H1\_S1 & \texttt{06ff404e} & Linux SwiftShader; 50~tok/s proxy tier (145.16m Eq.~1) \\
    Warm-HMR-250 & \texttt{s09} & \texttt{surgical\_9} & H1\_S1 & \texttt{06ff404e} & Linux SwiftShader; 250~tok/s proxy tier (48.63m Eq.~1) \\
    \midrule
    Post-Patch-Bare & \texttt{p2\_01} & \texttt{post\_tier2\_ab} & H0\_S0 & \texttt{06ff404e} & Linux SwiftShader; Post-Stage-2 server (23.84m Eq.~1) \\
    Post-Patch-Legacy & \texttt{p2\_02} & \texttt{post\_tier2\_ab} & H0\_S1 & \texttt{06ff404e} & Linux SwiftShader; Post-Stage-2 server (30.75m Eq.~1) \\
    \bottomrule
  \end{tabularx}
\end{table}

\subsection{Confounder Timeline, Accounting Reconciliation, and Runner Errata}
{\footnotesize
\begin{itemize}[leftmargin=*,itemsep=1pt,topsep=2pt]
  \item \textbf{Corpus Metadata \& 1017/1214 Confounder Timeline (\S\ref{sec:methodology}--\S\ref{sec:rq1}):} The 21-run longitudinal corpus spans 996~MB / 146 traces (849--1,682~tok/s; 16 1017, 5 1214; 5 clean-scene, 7 meta-budget, 9 workflow-hinted prompts; Turn-1 slicing strips 4--40 Era-1 debrief turns, correcting 50.14 to 27.06~min). Early logs mislabeled \texttt{L01--L03} (Legacy-1017, 10.4K--17.2K-char Era-1 skills, mean 41.67~min) and \texttt{RB-01} (Prewarm-Lap., 10.05~min, inheriting 14.4K-char Era-4 Vite~HMR via preset override) as bare. On true zero-skill 1017 (\texttt{Ref-Base}, 55.58~min), LLM took just 4.87~min (8.8\%, 1,598.9~tok/s); 85\%--90\% of the extra 40~min came from a Step-30 missing image-input declaration (51 blind browser runs, 46 Python luminance-histogram scripts) and host overload (\texttt{load average = 32.41}, 38.6~s/call, 41.8~min incl.\ 16 timeouts and 544~s polling vs.\ 3.9~min at Bare-Laptop's 4.56~s/call). True 1214 gains center on tighter reasoning (61.9\% vs.\ 68.9\%--72.6\% CoT), lighter shaders (16.7~ms frames), and batched image reads, with nearly serial tool issuance (1.03--1.08 calls/step, 2.4\%--7.0\% parallel). On Era-2 \texttt{L10}, zero main images cut TTFT 86.6\% (302.0 $\to$ 40.4~s, 5.3\%) while cold builds reached 71.9\% (12.67~min); full-stack co-design cut local tools to 24.5\%--35.4\% and returned 52\%--61\% to LLM. Exact Eq.~\eqref{eq:amdahl} $v_{5\%}$ knees span 794 (Legacy-Slowest), 3,077 (Bare-Laptop), and 3,483~tok/s (Era-2) vs.\ 10,788--11,792~tok/s after cutting $T_{\text{non-dec}}$ from 772.5 to 123.1~s (Hard-Lock) and 88.0~s (Prewarm-Fastest); Hard-Lock vs.\ Bare-Laptop input volume dropped 68.4\% (28.07M $\to$ 8.88M~tok).
  \item \textbf{Token-Bucket Proxy Calibration \& Unrun 1,000~tok/s Tier:} \texttt{rate\_\allowbreak limit\_\allowbreak proxy.py} calibrated 50.0, 249.9, and 1,032.9~tok/s ceilings (+3.3\% initial burst overshoot) with zero TTFT overhead. Because native multimodal decode already lands at 1,300--1,600~tok/s ($<$1.5$\times$ above 1,000 vs.\ $\sim$6$\times$ above 250~tok/s), \texttt{surgical\_9} used 50, 250, and native; the 1,000~tok/s tier was never executed on full tasks.
  \item \textbf{Unified Eq.~\eqref{eq:decomp} Main-Track vs.\ Proxy Telemetry Reconciliation:} All wall-time shares in Tables~\ref{tab:confounders}, \ref{tab:eras}, \ref{tab:surgical}, and \ref{tab:post_tier2} use single-track \texttt{.zstd} Eq.~\eqref{eq:decomp} accounting so concurrent subagents never subtract from $T_{\text{LocalTool}}$. On \texttt{s02} (40.10m Eq.~\eqref{eq:decomp} vs.\ 40.11m proxy), main decode is 3.89m (9.7\%; 228.7~s active at 1,498~tok/s + 4.5~s tail), main TTFT 12.94m (32.3\%), \texttt{wait\_agent} (Steps~142--143) 0.40m (1.0\%, 24.3~s), and Local Tool 22.75m (56.7\%); two off-critical-path subagents (1.52m dec + 1.78m TTFT) yield the 290-req proxy aggregate of 5.29m decode (1,296.8~tok/s, 411.6K output tok vs.\ 323.0K in \texttt{p2\_02}) and 13.35m (801.0~s) TTFT. On zero-subagent runs, client Eq.~\eqref{eq:decomp} TTFT exceeds proxy TTFT by +27.9~s (\texttt{s04}: 4.86 vs.\ 4.40m), +32.3~s (\texttt{p2\_01}: 2.64 vs.\ 2.10m), and +33.2~s (\texttt{p2\_02}: 3.42 vs.\ 2.86m) from JSON/base64 payload parsing before proxy timer start (13.1~ms/img, $R^2{=}0.993$).
  \item \textbf{Cross-Host Contract (s01 vs.\ RB-05), Runner Errata, \& WebGL Raw Ranges:} \texttt{s01} (9.88m) exceeds \texttt{RB-05} (3.55m) by 2.78$\times$ by design: clean prompt (\texttt{06ff404e} vs.\ \texttt{425d044b}), Linux CPU SwiftShader vs.\ macOS GPU, and 96 calls / 365.5K~tok vs.\ 65 steps / 169.1K~tok. For \texttt{s09}, re-evaluating bundled \texttt{konbini.html} (829.9~KB, 291 colors, drag 68.9\%, zoom 61.7\%, 0/0 errors) instead of Vite's 0.6~KB \texttt{index.html} confirmed PASS. In \texttt{post\_tier2\_ab}, \texttt{p2\_02} loaded 42 screenshots over 30 appends (peak 42, 0 offloads; 9 workspace PNGs from filename overwrites) and \texttt{p2\_01} loaded 46 over 46 appends (65 PNGs, 0 offloads); \texttt{L06}/\texttt{L07} matched closely (luminance $38.1\pm 37.0$). Client defaults \texttt{maxRequest\allowbreak Images=50} and \texttt{imageOffload\allowbreak CountQuantum=10} triggered 2 offloads in \texttt{s02} and 0 in \texttt{s03}--\texttt{s05}. Offline WebGL gate ($960\times 540$, ANGLE SwiftShader, zero network): 32/32 dioramas hit 192--609 4-bit colors, 27.8\%--99.9\% orbit-drag diffs, and 33.6\%--98.0\% zoom diffs (Post-Patch: 60~FPS / 16.7~ms, 365--523 colors, 96.3\%--98.5\% drag, 56.7\%--87.5\% zoom); edits hit 147--176 colors, 18.9\%--38.8\% drag, 23.6\%--46.3\% zoom. Manual 21-panel audit verified \texttt{L16} (3.97m) and \texttt{RB-05} (3.55m), noting tight framing on \texttt{L14} (2.61m) and sky overexposure on \texttt{RB-03} (8.88m, $\mu_{\text{lum}}{=}150.5$).
\end{itemize}
}

\subsection{Harness Tooling and White-Box SGLang Implementation Details}
{\footnotesize\sloppy
\begin{itemize}[leftmargin=*,itemsep=1pt,topsep=2pt]
  \item \textbf{Harness Evolution Stack:} Era~1 used legacy \texttt{web3d-harness} (\texttt{freeze/audit/review-pack}, \texttt{audit.mjs}, \texttt{/run}); Era~3 adopted Vite~8.4.4 HMR + warm Chromium; Era~4 added \texttt{virtual:w3d-parts}, background prewarming (\texttt{init --up}), and a Three.js r187 pitfall card; Era~5 fixed \texttt{hmrState.lastError} via \texttt{partErrors} and enforced HTTP~403 via \texttt{serve.mjs --fast-only}.
  \item \textbf{White-Box SGLang Source Locations \& Exact Forensics (Pre-Fix):} Cause~A occurs in \texttt{schedule\_batch.py} (\texttt{Req.bind\_multimodal\_cache\_namespace()}), setting \texttt{self.cache\_salt = "sglang-mm-v1:" + digest(identities)} (\texttt{s01}: 98.79\% hits, 4 misses, 75.3~s proxy TTFT; \texttt{s03}/\texttt{s05}/\texttt{s04}/\texttt{s02}: 81.83\%/67.54\%/58.34\%/76.61\%, 18/31/44/73 misses, 193.6--801.0~s TTFT). Cause~B stems from \texttt{--image-processor-backend pil} with \texttt{DeepseekV41ImageProcessor} unwired from \texttt{mm\_preprocess\_cache} (default 0), running \texttt{await asyncio.to\_thread(self.cpu\_patchify, ...)} serially over \texttt{for token in ids:}: across 176 image-unchanged \texttt{s02} calls (99.9\% hit), bucket TTFT rose from 269~ms (0~imgs) to 1,175 (9.4), 2,769 (29.7), and 3,769~ms (48.6), a $\sim$72~ms/img bucket slope (+69~ms/img OLS, 423.3~s total). Cause~C stems from unset \texttt{SGLANG\_VLM\_CACHE\_SIZE\_MB} defaulting to 100~MiB in \texttt{environ.py} (cached-prefix ViT skip in \texttt{mm\_schedule.py}): each $1600\times 1000$ screenshot yields a $39\times 24$ grid of 962 visual tokens ($\sim$1,265 net), taking $962 \times 5120 \times 2\text{ B} = 9.39$~MiB in BF16 (peak thrashing TTFT 8.97~s). Past 256K context, decoding entered 1M-context sparse-attention CUDA Graphs with zero eager fallback. In Table~\ref{tab:decode}, concurrent $\mathrm{BS}{>}1$ overlap over 66 calls (93.4~s, 29.4\% of decode time) explains 73.6\% of the 330.4~tok/s gap below Warm-HMR $\mathrm{BS}{=}1$ (243.3~tok/s; 67.6\% net vs.\ aggregate, as 150K--380K re-prefills preempted decode to 713.0~tok/s, min 305~tok/s); the 87.1~tok/s (26.4\%) residual reflects 256K+ CUDA-Graph share (39.3\% vs.\ 28.4\%, lifting step time 2.31 $\to$ 2.46--2.63~ms), code vs.\ visual-reasoning speculative acceptance (1,875--2,488 vs.\ 1,223--1,381~tok/s), and shorter responses (1,540 vs.\ 3,941~tok/call).
  \item \textbf{Two-Stage Lossless Patch Contract \& Exact Silicon A/B Timings:} Silicon A/B runs used the pure-production 8-GPU TP8+EP1 node without \texttt{--admin-api-key} overhead (verified at 2.299~ms/step on the pure-production $\tau{=}1.0$, $\mathrm{top\_p}{=}1.0$, 2.6K $\mathrm{BS}{=}1$ gate). On the deterministic 8-step, 11-screenshot benchmark, Stage-1+Stage-2 lifts append RadixCache hits from 0.0\% to 86.6\%--92.2\% (91.8\% on 11-image repeat) and cuts 10--11-image TTFT 2.09$\times$--2.39$\times$ (746.4 / 826.0 / 815.5 $\to$ 357.4 / 360.5 / 341.7~ms). In \texttt{post\_tier2\_ab}, \texttt{p2\_02} lifts RadixCache hits +23.05~pp (76.61\% $\to$ 99.66\%, 1 cold miss, 171.8~s proxy TTFT vs.\ 126.1~s on \texttt{p2\_01}), cutting wall time 9.35~min ($-$23.3\%, $-$10.49~min proxy TTFT); across 182 matched \texttt{p2\_02} vs.\ 221 \texttt{s02} steps, 31--50-image HIT drops 2.72$\times$ (3,627 $\to$ 1,333~ms) and append drops 5.91$\times$ (8,269 $\to$ 1,399~ms, +66~ms above HIT), while equal-image 31--42 overlap confirms 2.46$\times$ HIT (3,286 $\to$ 1,333~ms) and 5.53$\times$ append (7,738 $\to$ 1,399~ms). Post-patch proxy telemetry retains +22.6~ms/img (\texttt{p2\_02}) and +19.1~ms/img (\texttt{p2\_01}; 1.2--1.4~s at 31--50 imgs) plus +0.54--0.56~min client serialization; cold tools remain 77.9\%--79.4\% as proxy residual, and substituting Bare-Laptop's 4.56~s/shot GPU latency for Linux SwiftShader (9.98--17.3~s/shot)---scaling \texttt{p2\_01}'s 17.95~min by $4.56/9.98$ (8.20~min) or substituting Bare-Laptop's 6.38~min directly---leaves cold tools at 52.0\%--58.2\% on \texttt{p2\_01} and 47.2\%--60.8\% on \texttt{p2\_02} ($\sim$55\% midpoint). Stage-1 sets \texttt{SGLANG\_VLM\_CACHE\_SIZE\_MB=2048} (\texttt{kv\_cache\_configurator.py} \texttt{mm\_runtime\_reservation\_gb()} reserves +1.90~GiB/GPU from KV pool), \texttt{SGLANG\_MM\_PRECOMPUTE\_HASH=1}, \texttt{--mm-io-worker-num 16}, and \texttt{--enable-cache-report}. Stage-2 Patch~2A checks \texttt{origin\_input\_ids} for all four 62-bit (248-bit) canonical pad sentinels before bypassing \texttt{cache\_salt}. Stage-2 Patch~2B integrates \texttt{DeepseekV41ImageProcessor} with \texttt{MediaArtifactCacheMixin} (1~GiB host-RAM LRU, \texttt{torch.equal} bit-exact patches, 32-byte \texttt{identity} digests, parallel \texttt{io\_executor} cold batching).
\end{itemize}
}

\end{document}